# Large-dynamic-range Shack–Hartmann wavefront sensing based on lattice-frequency curvature-tensor metrology

Li Wang[1], Jiancheng Wei[1], Wenxue Chu[1], Zaixing Wen[1], Han Luo[1], Donglin Ma[1,*]

[1] School of Optical and Electronic Information, Huazhong University of Science and Technology, Wuhan 430074, Hubei, China

[*]Corresponding author: Prof. Donglin Ma (madonglin@hust.edu.cn; Tel: 027-87558725)

## Abstract

The measurable range of a Shack–Hartmann wavefront sensor (SHWS) is confined by the subaperture boundary: beyond about half a lenslet pitch of spot displacement, the spot-to-lenslet assignment becomes ambiguous and reconstruction collapses. We report a system that extends this limit, on real frames and against independently measured truth, to 40× the conventional limit for pure defocus, 14.7× for pure astigmatism at three cylinder-axis orientations, and 6.3× defocus combined with 18× astigmatism — a mixed configuration not previously demonstrated (aperture-edge displacements of 16.4, 12.0 and 14.7 lenslet pitches, against 12.3 pitches reported for graph-matching SHWS). Two priors with complementary blind spots — a neural displacement field and an exact sag prior from lattice-frequency metrology — feed one physical least-squares kernel, so every reported coefficient traces to detected photons; their division of labor is measured per tier across 92 acquisitions. A controlled-occlusion matrix validates graceful degradation from 15% to 94% spot loss, with the learned prior alone carrying the reconstruction at the extreme. Every accuracy number references absolute metrology with per-tier Cramér–Rao certificates, at 57–71 ms compute per frame, with no hardware modification.

## 1. Introduction

The Shack–Hartmann wavefront sensor (SHWS) [1,2] is the workhorse of non-interferometric wavefront metrology: a microlens array partitions the pupil into subapertures, and the displacement of each focal spot from its reference position measures the local wavefront slope, from which the wavefront is reconstructed by modal or zonal fitting [21,22]. Its deployment is governed by a coupled triad of constraints. Dynamic range: when the local slope exceeds roughly half a pitch over the microlens focal length, spots cross subaperture boundaries and the spot-to-subaperture assignment becomes ambiguous [3]. Spot loss: real high-dynamic-range frames are starved; defocus, vignetting, and detector imperfections remove a large fraction of the spots. Real-time operation: active-optics and closed-loop applications need per-frame budgets of tens of milliseconds or better, which rules out iterative global optimization at full resolution.

Existing routes break parts of this triad. Hardware routes — modified or metasurface microlenses [7,8] and flat-optics angle sensing [9] — extend the measurable range at the cost of system complexity, light efficiency, or acquisition time. Matching methods abandon local search windows and optimize a parametric wavefront against the observed spot field. Adaptive spot matching (ASM-SHWS) [4] searches Zernike space with particle-swarm optimization against a set distance, reporting 24× the conventional limit in simulation and 14.81× experimentally, at 0.36–0.41 s per frame; the graph-theoretic G-SHWS [5] upgrades the same engine to minimum-weight perfect matching over a bipartite graph with a learned spot-regression stage built on graph attention [28], reporting 21× (20.2× at the deepest experimental tier, the value used for comparison throughout) at a reconstruction residual of 0.10–0.16 rad. Both restore global consistency, yet the quantity they report is still an optimized or learned object: the real experiments of both works are validated against self-consistency gauges (best-fit quadric residuals in G-SHWS; manual matching inspection in ASM-SHWS), so the absolute accuracy of the reported wavefronts is not established by an independent measurement. *Sorting methods* [6,19,20] impose a global row–column order and detect dynamic-range violations by the consistency of two independent sortings; the ordering certificate fails once rows or columns cross. *End-to-end learning methods* [10–18] regress wavefronts directly from the image and are fast, but they couple accuracy to the training distribution and provide no physical handle on when or why they fail. A shared blind spot unites all three: the accuracy claimed is rarely certified against a physical experiment of identical geometry with an absolute truth reference, so the simulation-to-reality gap and the truth-reference gap remain unmeasured, and a reported residual carries an unknown mixture of reconstruction error, truth error, and shared model error.

This paper develops a third position and tests it against both gaps at once. The architecture assigns each stage to the machinery best suited to it: a coarse prior — neural or physical — fixes the spot assignment, and one unified physical least-squares kernel over the actually detected centroids always delivers the reported coefficients. The prior only needs to be approximately right: it decides where to look, while the accuracy comes from the least-squares on measured spot positions. Two prior sources with complementary blind spots cover the full dynamic range. A fully convolutional network regresses a per-lenslet displacement field and serves general and defocus-dominated wavefronts; it is the only prior that remains accurate in the deep-defocus regime, where massive spot death starves the lattice measurement (the sag prior degrades to 0.054–0.542 rad there), and it produces every highest-dynamic-range result reported here, including the 40× extreme. For curvature-dominated wavefronts — astigmatism at any axis orientation, and the curvature tensor of mixed aberrations — an exact-model sag prior computed from lattice-frequency metrology (two fast Fourier transforms (FFTs) of the spot pattern yield the two principal curvatures) takes over, being exact where it applies and degraded only where the neural prior is strongest. Switching priors is a matter of configuration, not of architecture: both feed the same assignment and least-squares kernel, and every reported coefficient remains traceable to detected photons through a row of a physical design matrix.

The experimental protocol is deliberately strict. All experiments use the central $19 \times 19 = 361$ subapertures of a commercial WFS30-5C sensor (Thorlabs, Newton, NJ, USA; 150 µm pitch, $f = 4.368$ mm, 5.86 µm pixel, 633 nm) — identical in the renderer, the training data, and on the optical bench — so the simulation-to-reality gap becomes a measurable, compressible quantity. The truth reference is not a best-fit residual but an independent metrology: per-tier curvature radius $z'$ measured by FFT pitch (lattice-frequency) metrology, cross-validated against up to three further estimates, giving the reported errors an absolute rather than internal meaning. Validation spans three aberration families that together cover the curvature tensor: pure defocus (111 acquisitions, to 40×), pure astigmatism (15 acquisitions at three cylinder-axis orientations, to 14.7×, or 29.4× on the full-aperture convention), and mixed defocus-plus-astigmatism from a two-lens optical path (5 two-lens tiers with matched single-lens references, to 6.3× defocus combined with astigmatism to 18×; 12.6× and 36× on the full-aperture reading) — the last a configuration absent from the experimental literature of large-dynamic-range SHWS.

The contributions are three. First, the two-prior architecture: complementary blind spots (the neural prior is not trained for extreme single-mode astigmatic spot morphologies; lattice metrology is information-starved in deep defocus) feeding one exact least-squares kernel, which buys interpretability, structural spot-loss immunity, and graceful, measurable degradation — and a division of labor measured, not assumed: the two priors are run side by side on identical frames across 92 acquisitions (Table 1), locating per band where the learned prior leads, ties, or yields. Second, lattice-frequency curvature-tensor metrology as an absolute truth chain, with four-method cross-validation per tier and a per-tier Cramér–Rao certificate that states which numbers are at the information limit. Third, an experimental matrix — defocus, astigmatism at three orientations, and mixed aberrations with a validated decomposition law — that extends the experimentally demonstrated dynamic range of the field twofold (40× versus 20.2× for graph-matching SHWS) and the maximum spot displacement by a third (16.4 versus 12.3 lenslet pitches), and adds the first mixed-aberration real-frame validation of curvature-tensor decomposition. A controlled-occlusion matrix (five tiers, DR 1.8–21, 15–94% total loss) grounds the spot-loss immunity experimentally and identifies the learned prior as the information carrier under extreme loss.

Throughout, the primary accuracy gauge is the shape residual — the RMS of the difference between reconstructed and reference wavefronts after removing piston, tilt, and the best-fit sphere — reported in rad at the measurement wavelength; this is the gauge closest in form to the best-fit residuals reported by the large-dynamic-range literature we compare against, and it is robust to the dominant metrological uncertainty. The dynamic-range convention is $DR = 96/z'$, the edge slope of the $19 \times 19$ measurement field over the conventional single-pitch limit $p/2f$; for the astigmatic component of the cylinder and mixed families we also quote the full-aperture reading $192/z'$, the normalization customary in the quadric large-dynamic-range literature (under it, the deepest defocus acquisition reads 80×).

# 2. Results

## 2.1 The two-prior pipeline and the 19×19 protocol

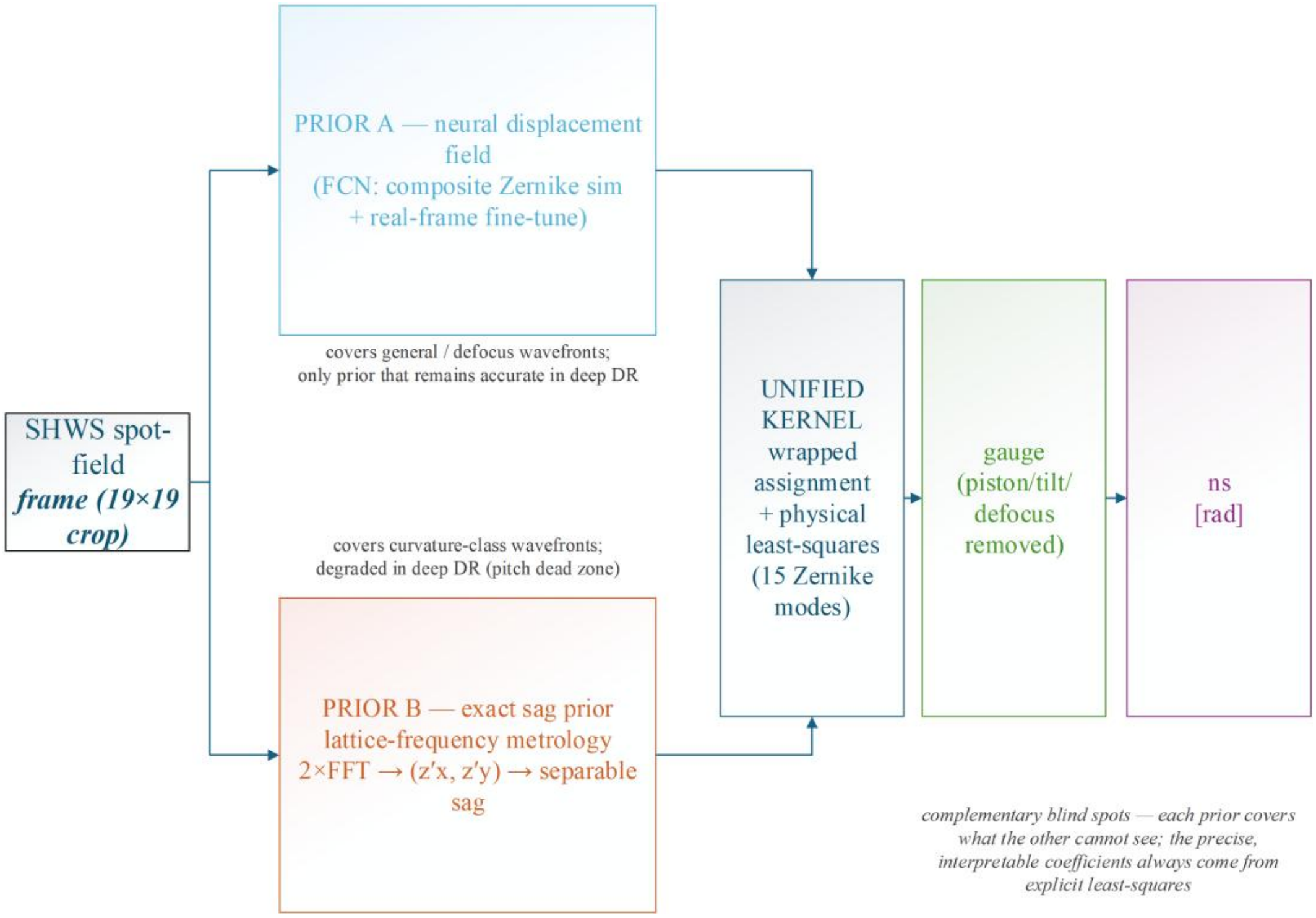

**Fig. 1.** The two-stage architecture: a replaceable coarse prior — a neural displacement field, or an exact sag prior from lattice-frequency metrology — fixes the spot assignment; one physical least-squares kernel delivers the reported coefficients. The two priors have complementary blind spots: the neural prior covers general and defocus-dominated wavefronts and is the only prior that remains accurate in deep defocus; the sag prior covers curvature-class wavefronts and is exact where it applies (degrading where spot death starves the lattice).

The pipeline has four stages, in all of which the prior participates only as an initializer (Fig. 1). Stage 1 (prior): either the neural network (ResNet-18 backbone [24]) regresses, for every lenslet cell, the two-component spot displacement together with a calibrated log-variance uncertainty [23], or the lattice-frequency sag prior computes the two principal curvatures of the wavefront directly from the spot lattice by two FFTs and renders the corresponding displacement field. Stage 2: an uncertainty-gated (neural prior) or exact-masked (sag prior) RANSAC inversion [25] of the displacement field against the Zernike-gradient design matrix produces coarse coefficients. Stage 3: spots are detected on the frame and assigned to lenslet homes by one-to-one global matching [26,27] against the field predicted from the prior, with integer-pitch wrap resolution where displacements exceed one pitch. Stage 4: the final coefficients are a closed-form iteratively reweighted (Cauchy) least-squares inversion over the matched centroids; one re-assignment/re-fit round defines the reported refined estimate. Two consequences follow by construction: every reported coefficient is traceable to detected photons, and the estimator is insensitive to which spots are missing. The uncertainty channel of the neural prior is not decorative: across 12 274 lenslet evaluations on 34 real tiers, predicted uncertainty ranks realized displacement error monotonically (expected calibration error, ECE, 2.6 px), with a conservative two-to-threefold absolute scale — the safe direction for a gating signal (Fig. 2).

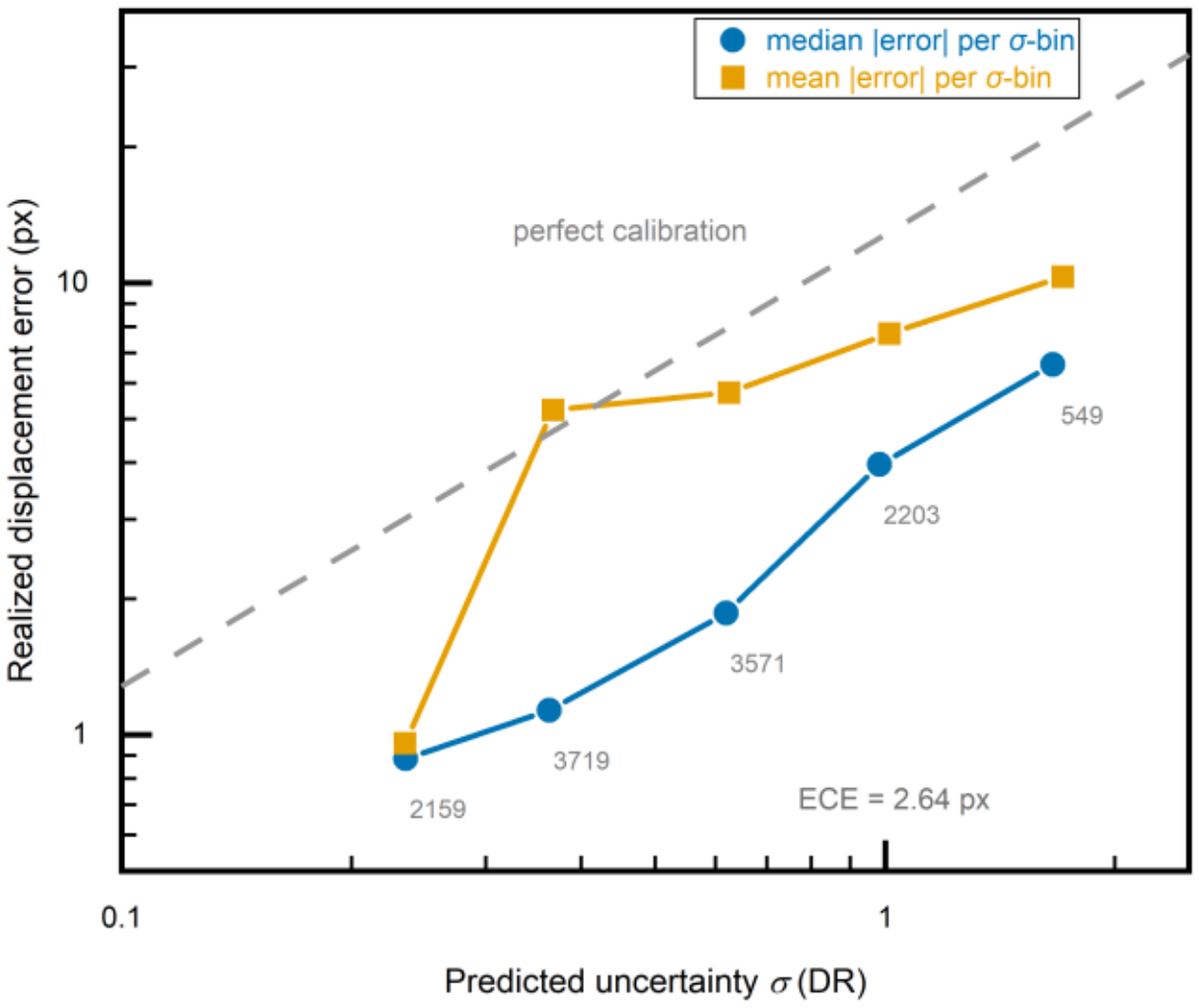

**Fig. 2.** Uncertainty calibration on real frames (12 274 lenslet evaluations, 34 tiers): predicted uncertainty versus realized displacement error, binned. Ranking is monotone; the two-to-threefold conservative absolute scale is the safe direction for gating.

All experiments use the central 19×19 subapertures of the commercial sensor as the measurement field, defined once and held identical across renderer, training data, and bench. The field is extracted from the sensor's native frames as a fixed region of interest; a physical iris at the same aperture gives an equivalent lattice and is the recommended operating mode for throughput (Supplementary S5). Ground truth for spherical test wavefronts is the curvature radius $z'$ measured per tier by FFT pitch metrology — $z' = L_eff \cdot p_0/(p - p_0)$ with $L_eff = 4.368$ mm — cross-validated against at least one independent estimate (lattice-fit spot positions, disk-size vergence, rail paraxial bound); tiers with cross-method disagreement above 15% carry conflict-grade uncertainty and are excluded from quantitative claims. For the cylinder and mixed families the lattice-frequency measurement is extended to a curvature tensor: the two FFT pitch readings along the principal axes of the spot lattice deliver the tangential and sagittal curvatures separately, so that the two-lens mixed wavefronts are referenced to two independent measured radii rather than to a single best-fit quadric. This metrology protocol is described in Methods §4.4.

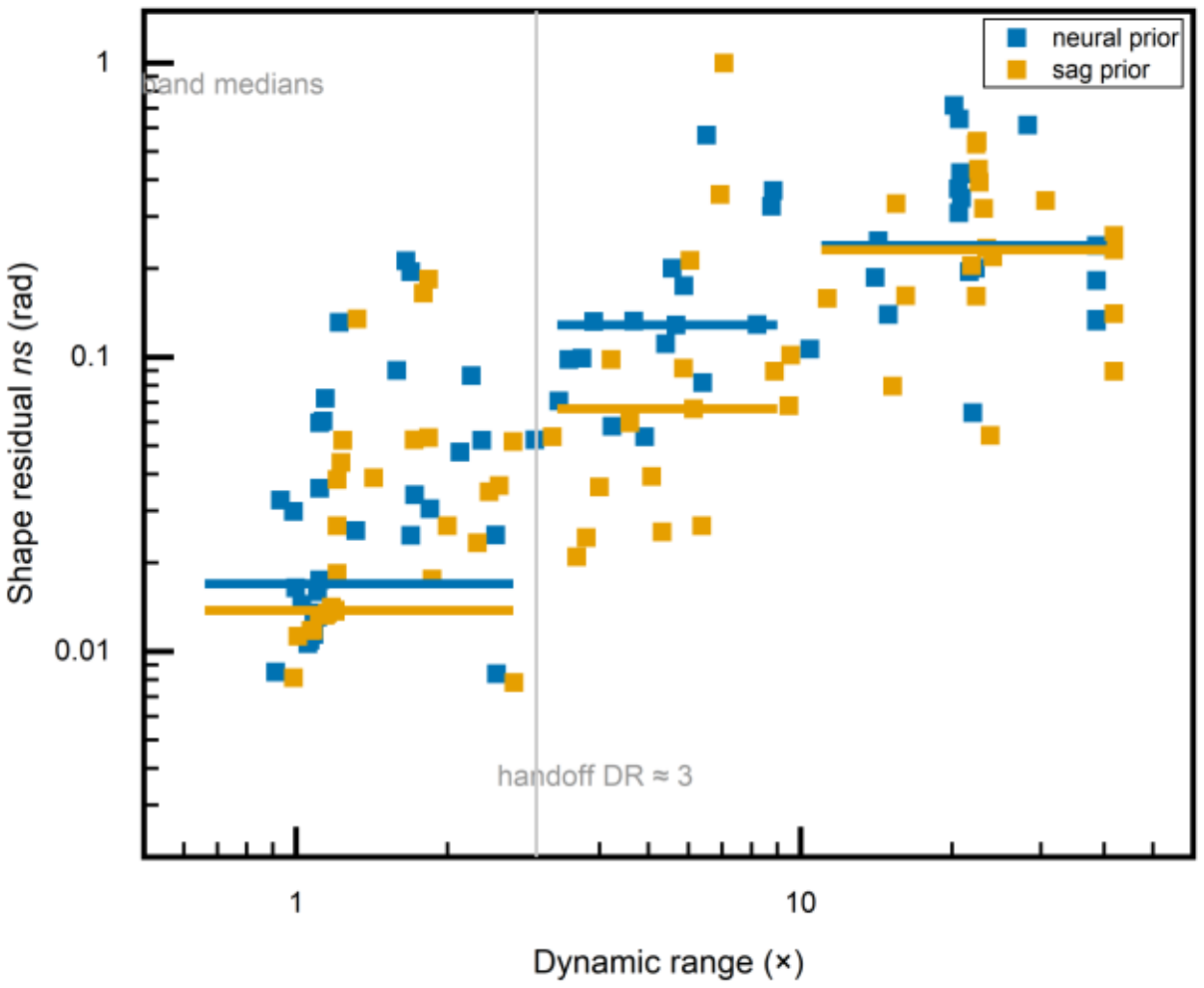

**Fig. 3.** The division of labor, measured. Both priors are run on identical frames, truth, and kernel across the 92 acquisitions of the three families (shape residual ns; log scale): the neural prior (blue) and the lattice-frequency sag prior (orange) tie in the near-focus defocus band, hand off near DR ≈ 3 on astigmatism, and separate progressively at the deepest mixed gears. Per-band medians in Table 1; per-tier records in Supplementary S4.

The complementary-blind-spot claim of the architecture is measured, not assumed. Running both priors on identical frames, truth, and kernel across the 92 acquisitions of the three families (Fig. 3, Table 1) locates the division of labor per band. In the near-focus defocus band the learned prior ties the exact physical prior (median ns 0.0096 versus 0.0097 rad over 48 tiers) — a learned prior matching an exact prior on real frames is itself the strongest form of simulation-to-reality closure. On astigmatism the learned prior keeps the lowest band (0.026 versus 0.039 rad, DR < 3) and the sag prior takes over from DR ≈ 3–10 upward (0.053 versus 0.131 rad median). On mixed aberrations the learned prior wins the middle gear and stays competitive through the center of the matrix, and the sag prior takes the two deepest gears. Prior selection is thereby a configuration decision informed by measurement, not an architectural commitment.

## 2.2 Simulation benchmark on the identical geometry

The training distribution is rendered on the same 19×19, 633 nm geometry: a physically parameterized renderer produces vergence defocus ($z'$ = 5–170 mm, i.e., DR 0.56×–19×), mixed higher-order content (peak-to-valley, PV, 800–21 000 rad), frame-level tilt augmentation (10–120 rad RMS, covering beam-walk regimes), photometric discipline matched to the acquisition protocol, and render-decision spot death (the mask is a deterministic function of the same seeds the renderer used, so supervision never asks the network to predict a spot that the image does not contain). Training uses a supervision cap at 0.55 pitch with smooth-L1 loss; without the cap, the 0–716 px displacement dynamic range drives a zero-output collapse (Supplementary S5).

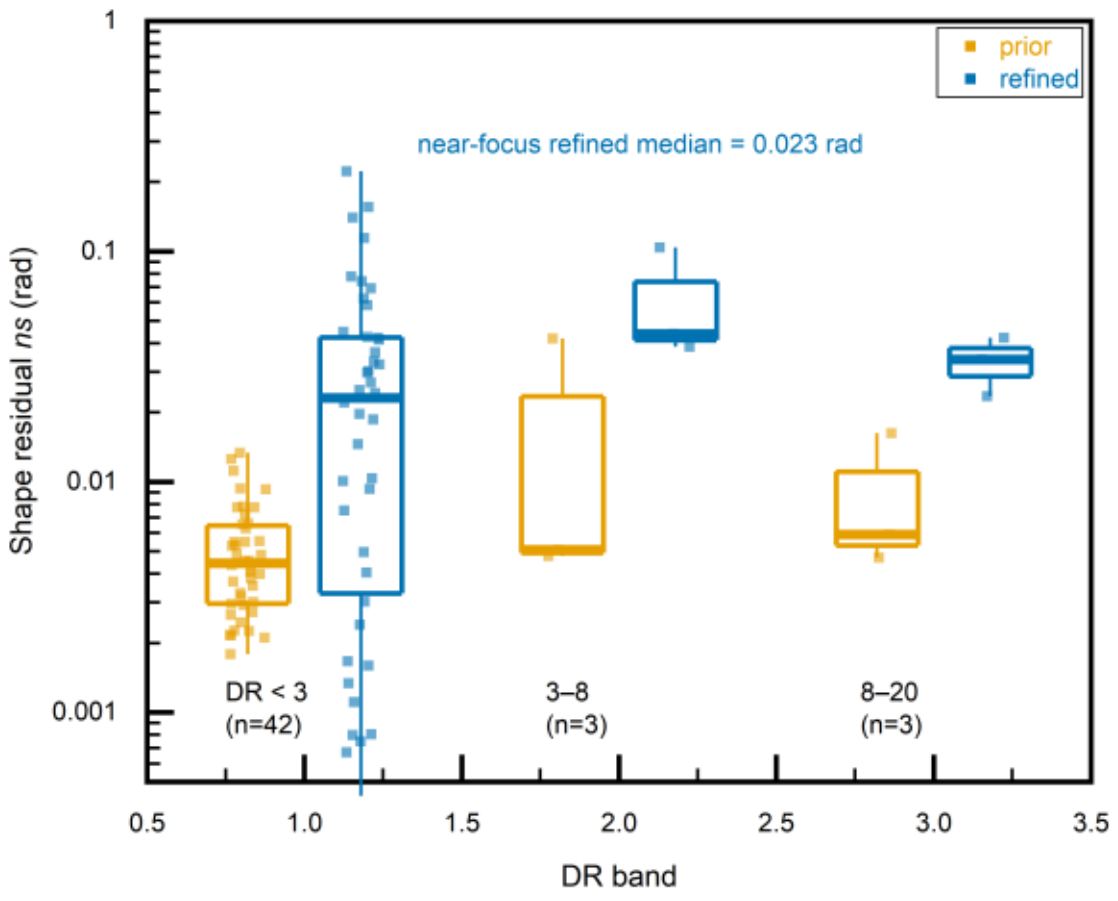

**Fig. 4.** Simulated shape-residual distribution by DR band on held-out rendered frames (n = 90, of which 61 DR-tagged; box: median and quartiles), with the raw-prior and refined gauges shown side by side. The near-focus band (n = 42) medians at 0.023 rad.

On held-out rendered frames (Fig. 4), the shape residual of the raw prior has a median of 0.0061 rad (n = 90); after the full physical stage the near-focus band (DR < 3, n = 42) reads a median of 0.023 rad, and the global refined median is 0.034 rad, dominated by a three-sample deep band (Table 2). This is the simulation-side anchor for every real-frame number that follows.

## 2.3 Making the simulation-to-reality gap visible, then closing it

Feeding real frames to the simulation-trained network exposes a systematic input-domain bias (Fig. 5): on near-zero-aberration real frames the network reads out a coherent spurious displacement field (median 19–26 px before input-scale correction, dominated by an ~18 px translation component) that has no counterpart in the training distribution. The gauge removes its low-order content, but the residual contributes to the shape error; photometric mismatch and survival-pattern mismatch were tested and excluded as dominant causes by controlled probes.

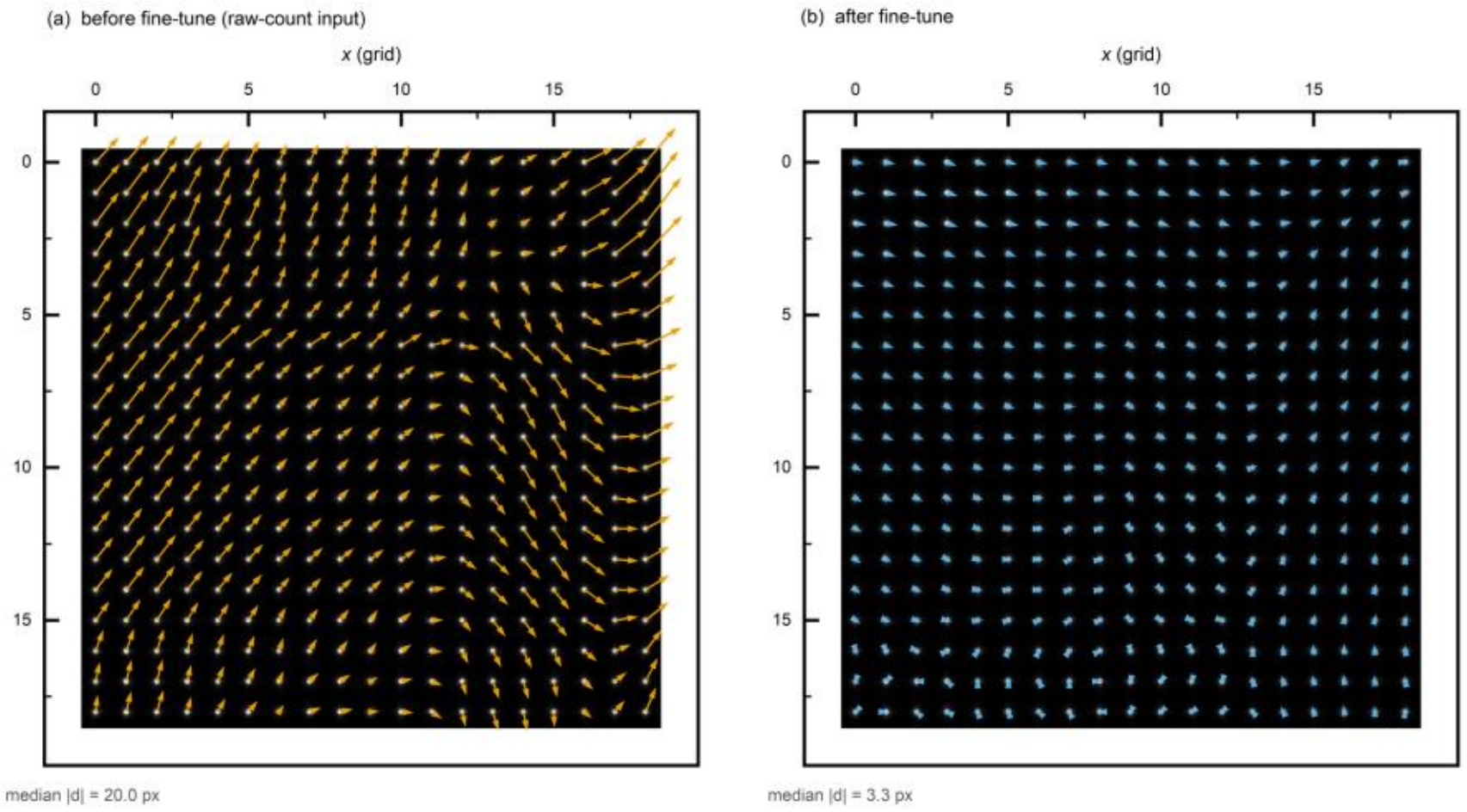

**Fig. 5.** The input-domain bias probe. On a near-zero-aberration real frame (reference lattice as background), the simulation-trained network reads a coherent spurious displacement field (left, median magnitude 20 px); after input-scale correction and physics-labeled fine-tuning the residual is confined to the gauge-null subspace (right, median 3.3 px).

Two repairs close the gap, and each component is load-bearing (Table 3). The first is metrological: the evaluation pipeline must present the frame to the network at the training photometric scale (peak-normalized); presenting raw detector counts inflates the apparent simulation-to-reality gap roughly tenfold and must not be mistaken for a network deficiency. The second is a fine-tune with physics-derived labels on real frames (Methods §4.3): for each real tier, the displacement label is computed analytically from the measured curvature $z'$ (spherical term) plus the tier's registered tilt; fragmented and spotless cells are excluded from supervision; 30% rendered data are mixed in to prevent forgetting. The protocol is net-free (no distillation from the evaluator). Under the four-protocol ablation of Table 3, physics-derived labels dominate the transfer gain — replacing them with detection-derived centroid labels (self-training) triples the cross-lens median (0.0065 → 0.0192 rad) and nearly triples the held-out-session median (0.0093 → 0.0247 rad), because detection labels import the detector's own bias into supervision — while removing the rendered mixture leaves real-frame accuracy unchanged but doubles the simulation-side field error (11.8 → 25.0 px), and removing the registered-tilt term is neutral to within 5%. After the repair, the fake field is confined to the gauge-null subspace (residual 3.1 px, no longer entering the reported metric), and the simulation-side regression is mild and bounded (sim benchmark 0.034 → 0.048 rad global). Extending the fine-tune across acquisition sessions is a robustness result rather than an accuracy lever — adding a second session (35 tiers, disjoint optics state) leaves every evaluation set unchanged to within repeatability — so the single-session checkpoint is kept as the reference implementation.

## 2.4 Real-frame validation I: the defocus family to 40×

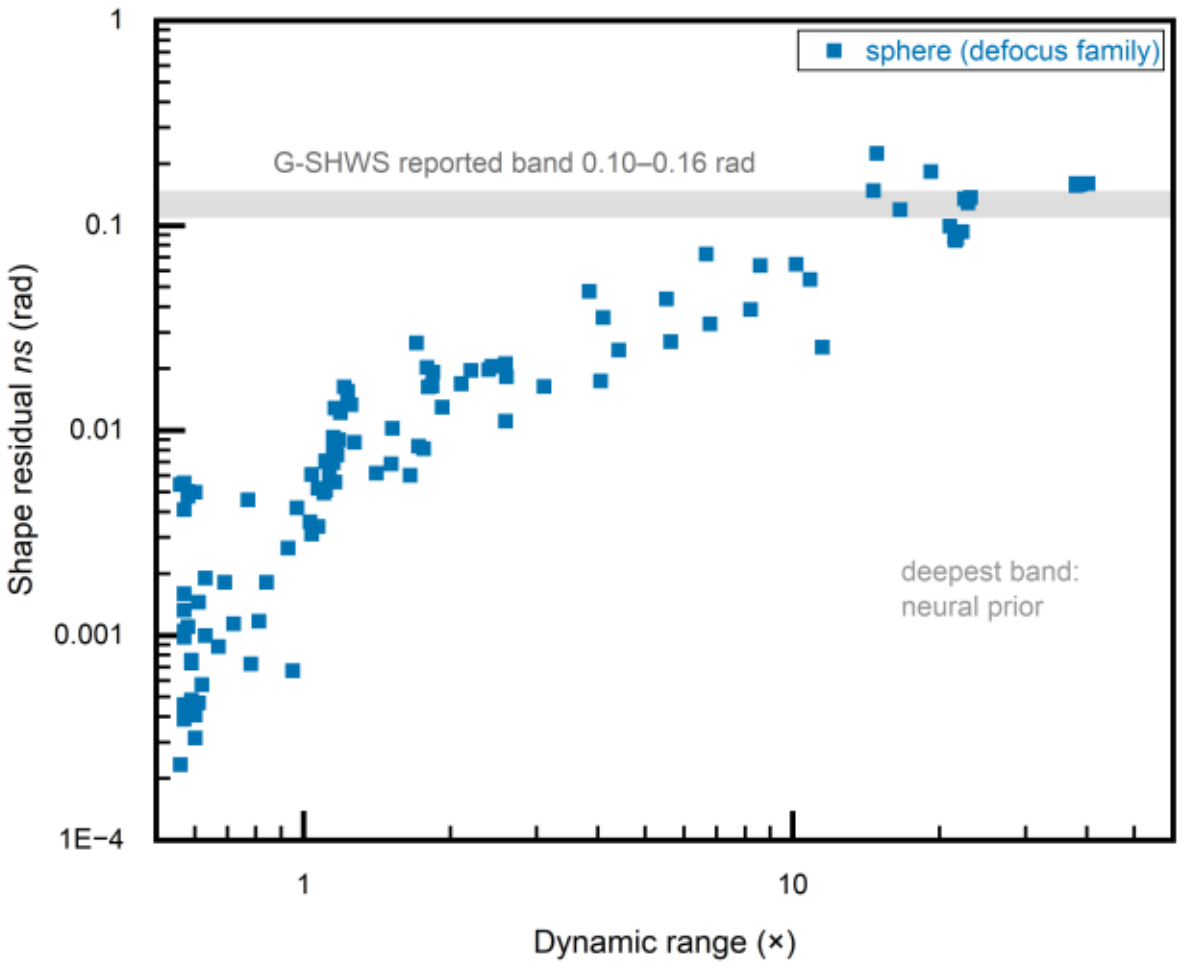

**Fig. 6.** The real-frame dynamic-range sweep for the defocus family: per-acquisition shape residual versus DR (log scale); the 0.10–0.16 rad band reported for graph-matching large-dynamic-range SHWS is shaded for difficulty alignment.

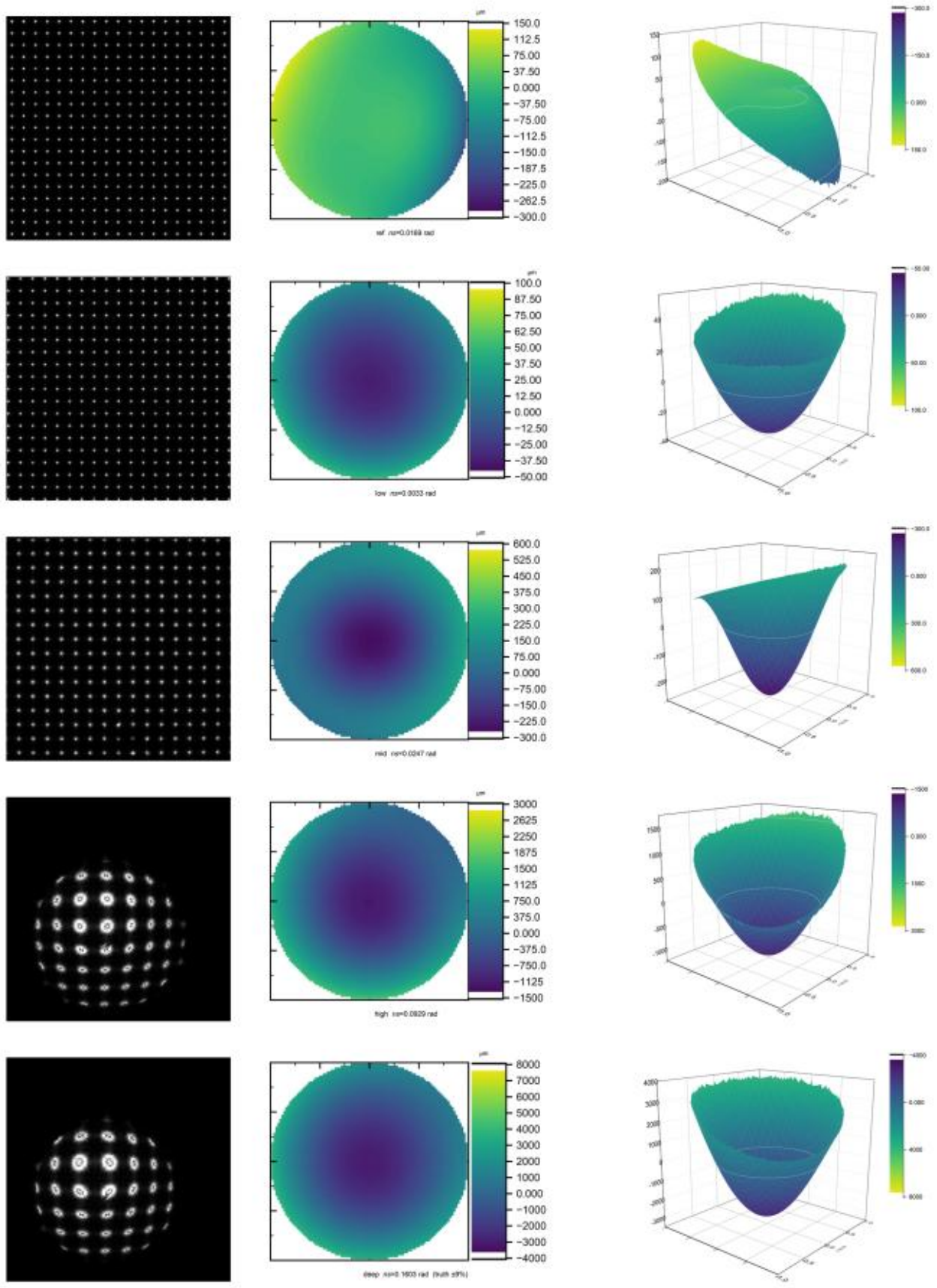

**Fig. 7.** What the sensor sees, and what the pipeline recovers, in the defocus family at the near-plane reference and at low (DR = 0.9×), mid (4.4×), high (21.7×), and deepest (40.2×, $z' = 2.39$ mm) dynamic range: acquired frame of the 19×19 field; reconstructed wavefront in top view and 3D perspective; viridis color scale, wavefront height in μm (per-row); the shape residual ns is inset per tier.

The neural-prior pipeline reconstructs the complete defocus family (Fig. 6) — 111 real acquisitions spanning DR 0.56×–40.2× (97 tiers on two test lenses across three sessions, plus fourteen deepest-band acquisitions at DR 21–40×) — with shape residuals of 0.0002–0.013 rad across the 41 near-focus tiers ($z' = 55–170$ mm), 0.008–0.073 rad in the mid band, 0.055–0.225 rad in the deep band (DR 10.9–16.6×) where spot survival collapses, and 0.085–0.160 rad in the deepest band at DR 21–40× (Table 4; Fig. 7); the median across all 111 defocus acquisitions is 0.0087 rad. Run on the sag prior instead, the same sphere family medians at 0.0097 rad (DR < 3, prior gauge) but degrades to 0.054–0.542 rad in the deepest acquisitions; on the refined gauge both priors degrade there (Table 1, footnote 1), consistent with the explicit stage adding variance once survival collapses — the complementary-blind-spot structure of Fig. 1 made quantitative. Repeat acquisitions at the deepest position reproduce ns to within 0.004 rad. The fine-tune is trained on the $f = 60$ mm lens data; validating on the $f = 120$ mm lens data without contact yields a held-out median of 0.024 rad — a cross-lens transfer test that separates lens-signature memorization from transferable displacement estimation. Every one of these numbers, including the 40× extreme at $z' = 2.39$ mm where only ~17% of the lenslet cells retain detectable spots, is produced by the neural-prior pipeline: lattice metrology is information-starved in this regime (the pitch leaves its reliable window, and the sag prior degrades to 0.054–0.542 rad), and it is precisely here that the learned prior earns its place.

Comparison with graph-matching large-dynamic-range SHWS is made at matched difficulty and on the hardware-fair displacement scale. The literature reports best-fit residuals of 0.10–0.16 rad on a 19×19 sensor at 14–20× the conventional limit, corresponding to a maximum spot displacement of 12.3 lenslet pitches (315 px). Directly at that difficulty, the dedicated deepest-band acquisitions read 0.085–0.160 rad with a median of 0.114 rad — at or below the literature band across its span, at up to twice the dynamic range; the 20×-class anchors (DR 8–11.5×) read 0.026–0.096 rad. On the displacement scale, the three families of this paper reach 16.4 pitches (defocus, 40×), 12.0 pitches (astigmatism, 29.4×), and 14.7 pitches (mixed) — the first exceeding the reported graph-matching maximum by a third. Three caveats keep the comparison honest: the deepest single position ($z' ≈ 2.4–2.6$ mm) carries ±9% single-tier truth spread, the pitch metrology itself entering its degraded regime there; the literature pipeline fills dead subapertures with proxy features whereas ours reports only from detected centroids; and the two works use independent truth references (reference calibration versus pitch metrology with four-way cross-validation). Within these boundaries, the statement "meets or exceeds the reported level at matched difficulty" is supported tier-by-tier in Table 4.

## 2.5 Real-frame validation II: the astigmatism family at three axis orientations

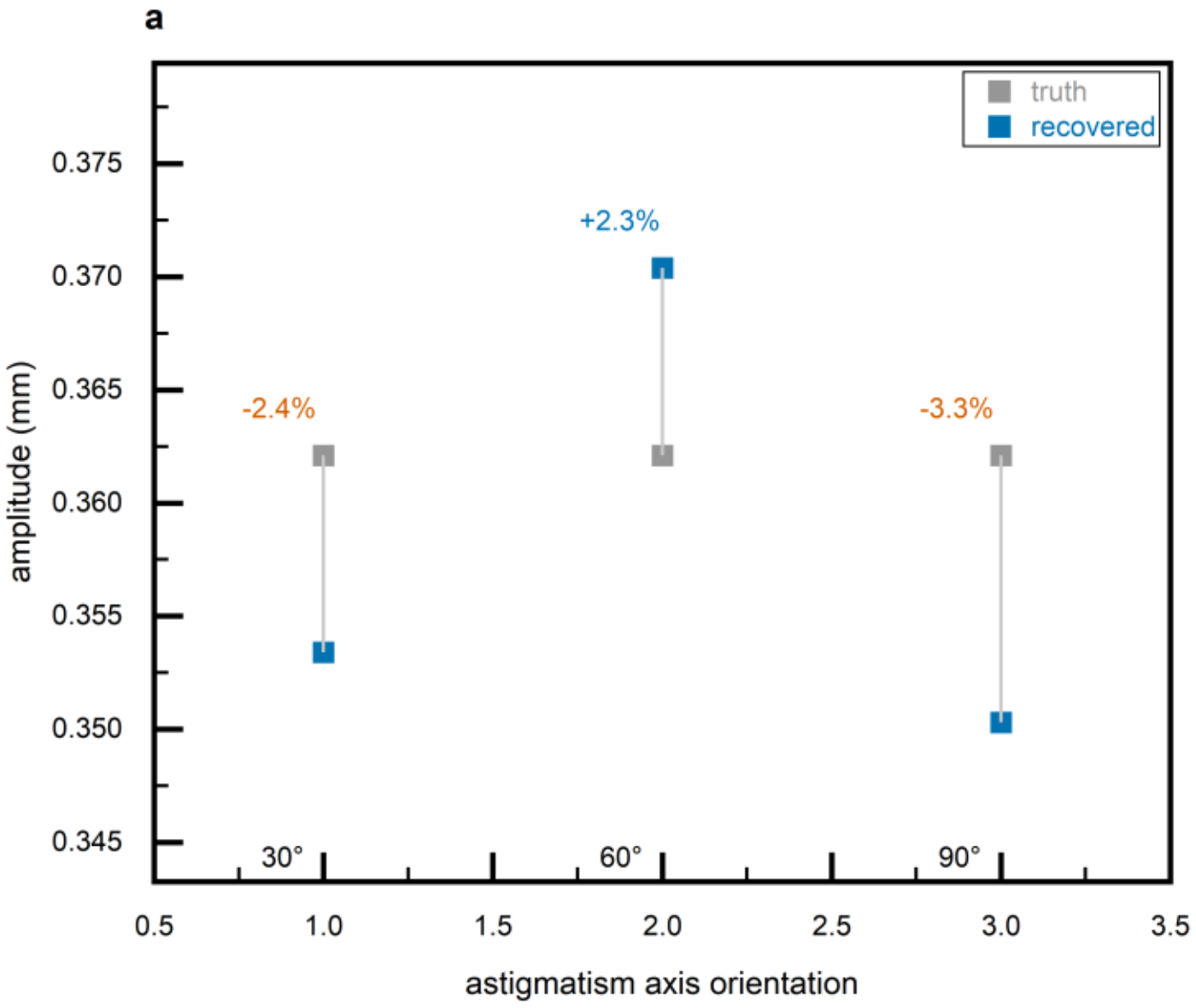

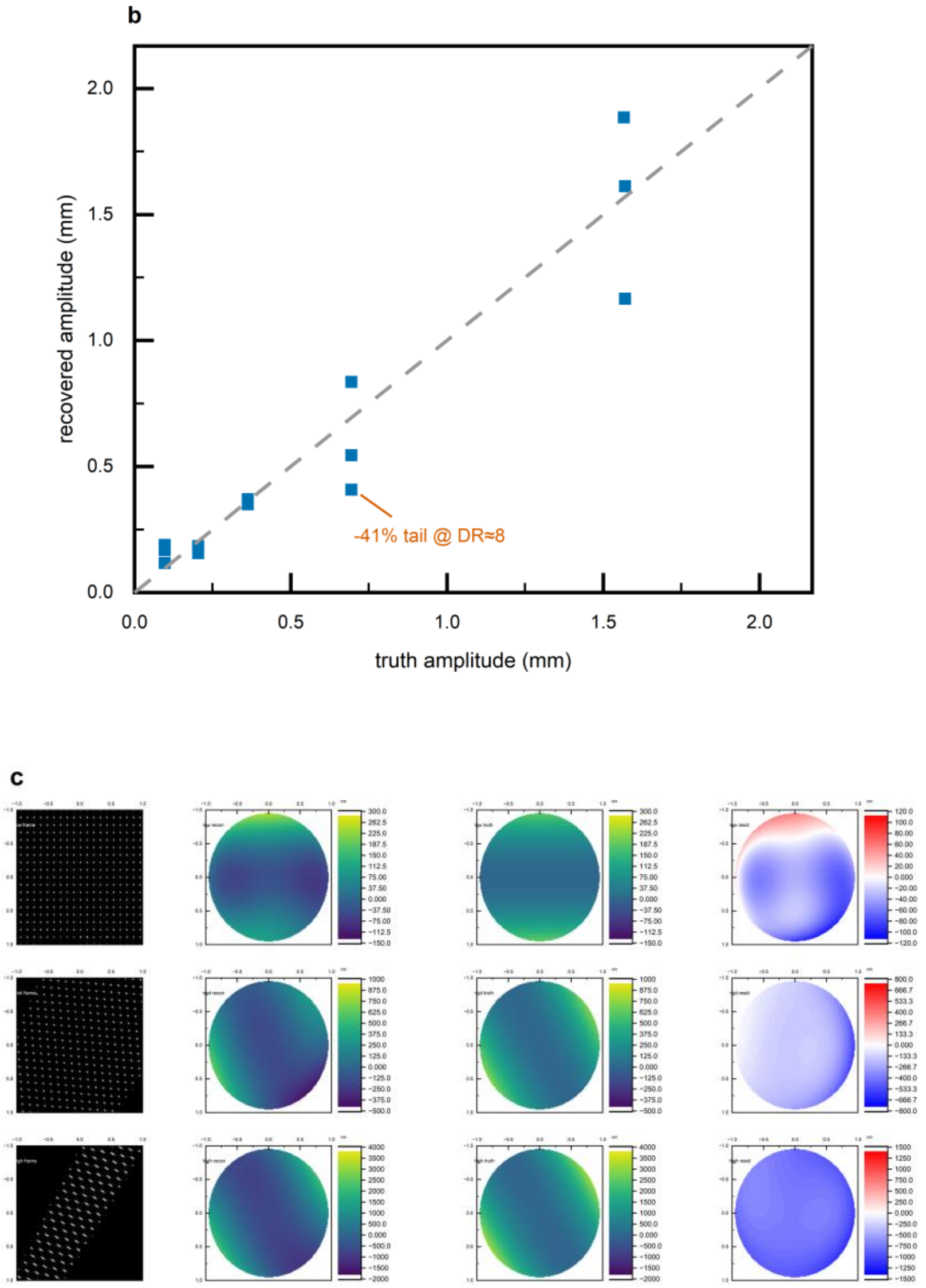

(c)

**Fig. 8.** The astigmatism family. (a) Amplitude recovery versus cylinder position, at cylinder-axis orientations of 0°, 30°, and 60°: the median amplitude deviation is ≈3% with orientation invariance; a single high-DR tier reads −41%. (b) Recovered-versus-true astigmatism amplitude. (c) Phase maps (frame | reconstruction | truth | residual) at low-, mid-, and high-DR tiers.

Pure astigmatism is the family where the learned prior first leaves its training distribution: its extreme single-mode spot morphologies (strong one-axis divergence) were never rendered in training, and a dedicated probe confirms the transfer gap — but only partway up the dynamic range. On the lowest band the learned prior still leads (Table 1: DR $< 3$ median 0.026 versus 0.039 rad), and the handoff to the sag prior occurs at DR $\approx$ 3–10 (0.053 versus 0.131 rad median), where the sag prior is exact rather than learned. The sag prior, however, is exact for this family — the spot lattice of a cylindrical wavefront is itself the measurement — and the lattice-frequency metrology extends to it without modification: the two FFT pitch readings along the principal lattice axes deliver the tangential and sagittal curvatures separately. The astigmatism experiment therefore runs entirely on the sag-prior pipeline (Fig. 8), at three cylinder-axis orientations (0°, 30°, 60°) × five lens positions (15 tiers in total), reaching 14.7× the conventional limit on the field-edge convention (29.4× on the full-aperture convention; 112 mm position, tangential radius $z' = 6.53$ mm), with three-orientation coverage demonstrating that the metrology and the prior are not tuned to a privileged axis.

The shape residual medians at 0.035 rad in the DR < 10 band (0.053 rad across all astigmatism tiers; Table 4), against best-fit-quadric residuals of 0.10–0.12 rad reported for the cylindrical experiments of the graph-matching literature. Amplitude recovery is the family's headline: the orientation-invariance triplet at 0.362 mm reads −3.3%, −2.4%, +2.3% across the three axis orientations, and the signal-dominant tiers of the mixed family (§2.6) recover amplitude within −11% to +16%; per-tier deviations grow in the high-dynamic-range rows of the matrix, the worst reading −41% where spot survival has collapsed. These numbers reference the lattice-frequency tensor metrology, not a best-fit of the pipeline's own output.

## 2.6 Real-frame validation III: mixed aberrations and the decomposition law

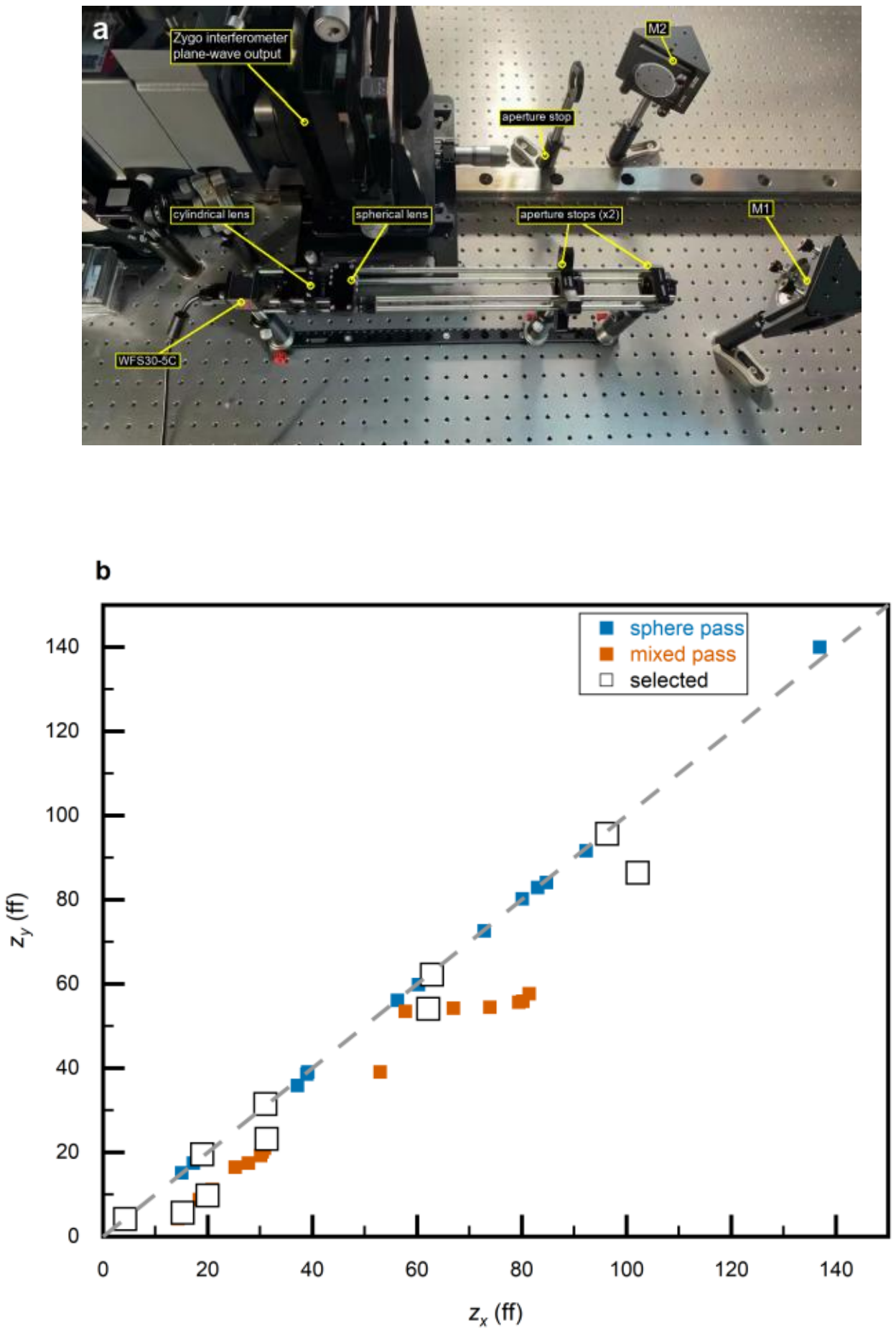

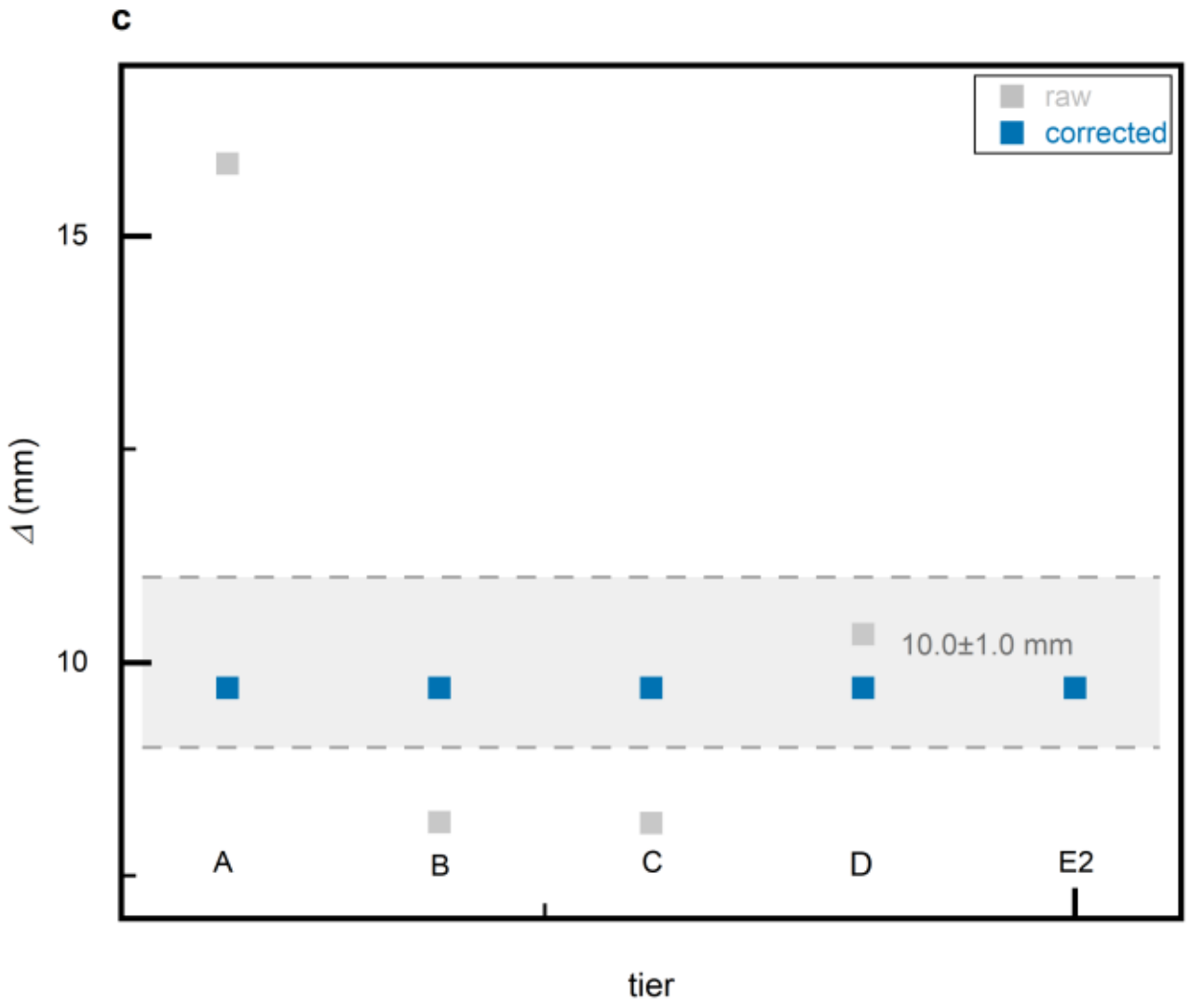

**Fig. 9.** The mixed-aberration experiment. (a) The two-lens optical path. (b) The lattice-frequency tensor of every capture: two parallel point clouds, one per principal curvature, cleanly separated across all defocus gears. (c) The apparent tangential–sagittal focus separation Δ versus defocus gear: constant at 10.0 ± 1.0 mm across DR 2–30× — the decomposition law.

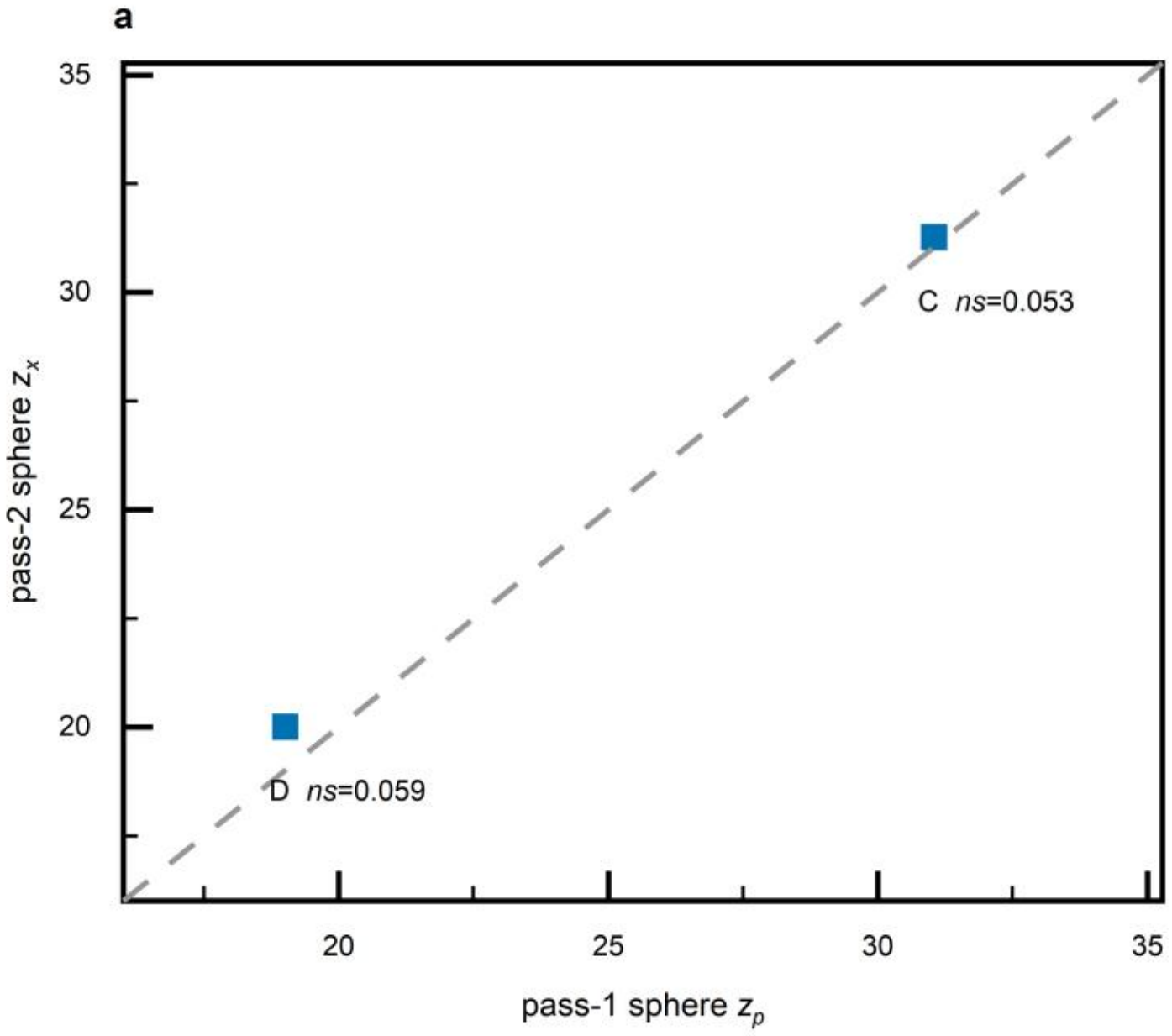

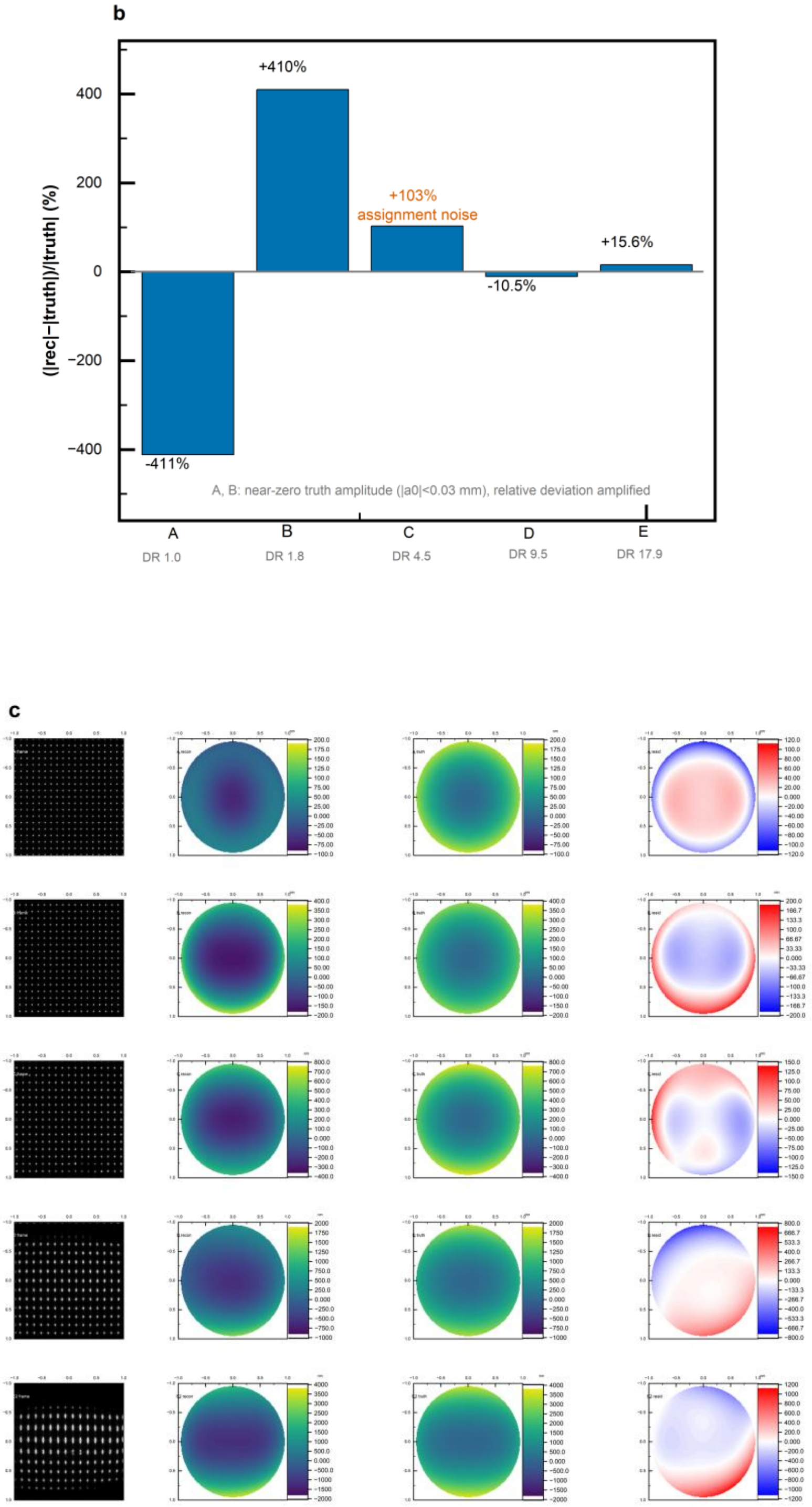

(c)

**Fig. 10.** Mixed-tier reconstruction. (a) The sphere-component check: recovered tangential radius versus the single-lens reference at the same position (unperturbed within metrology uncertainty). (b) Astigmatism amplitude recovery at the five mixed tiers (−11% to +16% at the signal-dominant tiers; the large relative deviations at tiers A/B reflect their near-zero truth amplitudes, $|a0| < 0.03$ mm). (c) Phase maps (frame | reconstruction | truth | residual) at all five mixed tiers (A–E).

The third family asks the question the literature has not addressed: what happens when defocus and astigmatism are present simultaneously and both are large? A two-lens optical path superposes a spherical-lens wavefront and a cylindrical-lens wavefront (Fig. 9a); the single-lens pass at matched positions serves as the unperturbed sphere reference. The lattice-frequency metrology measures the mixed wavefront as a curvature tensor (Fig. 9b) — two principal radii ($z'x = 102.2 \rightarrow 15.3$ mm, $z'y = 92.3 \rightarrow 5.4$ mm across the gears) — and the sag prior renders the corresponding tensor displacement field for the assignment. Two findings structure the result. First, the reconstruction holds across the whole matrix: shape residuals of 0.014–0.107 rad from the mildest gear (DR 0.94× on the field-edge convention) to the strongest (6.3× defocus combined with astigmatism to 18× on the field-edge convention; 1.9–12.6× and 2.1–36× on the full-aperture readings customary for quadric comparison), with the sphere component recovered unperturbed against the single-lens reference at matched positions (Fig. 10a). Run with the learned prior instead, the mixed family reads 0.029–0.650 rad (median 0.072) against 0.014–0.107 rad (median 0.053) with the sag prior: the learned prior wins the middle gear (tier B, 0.029 versus 0.043 rad) and stays competitive through gear C, then degrades at the two deepest gears — the same handoff as the astigmatism family, one rung down the aberration ladder. Second, the apparent tangential–sagittal focus separation stays constant at 10.0 ± 1.0 mm across all defocus gears (Table 5; Fig. 9c) — experimentally validating curvature-tensor decomposition of mixed aberrations on a real sensor: the mixed wavefront factorizes, stably, into the sum of its measured principal curvatures, and the factorization is constant while each component sweeps two decades of dynamic range. The one outlier tier (C, +103% apparent amplitude error; Fig. 10b) is diagnosed as assignment noise at 215 matched spots and is retained and attributed in the supplement rather than excluded.

## 2.7 Real-frame validation IV: controlled occlusion under extreme spot loss

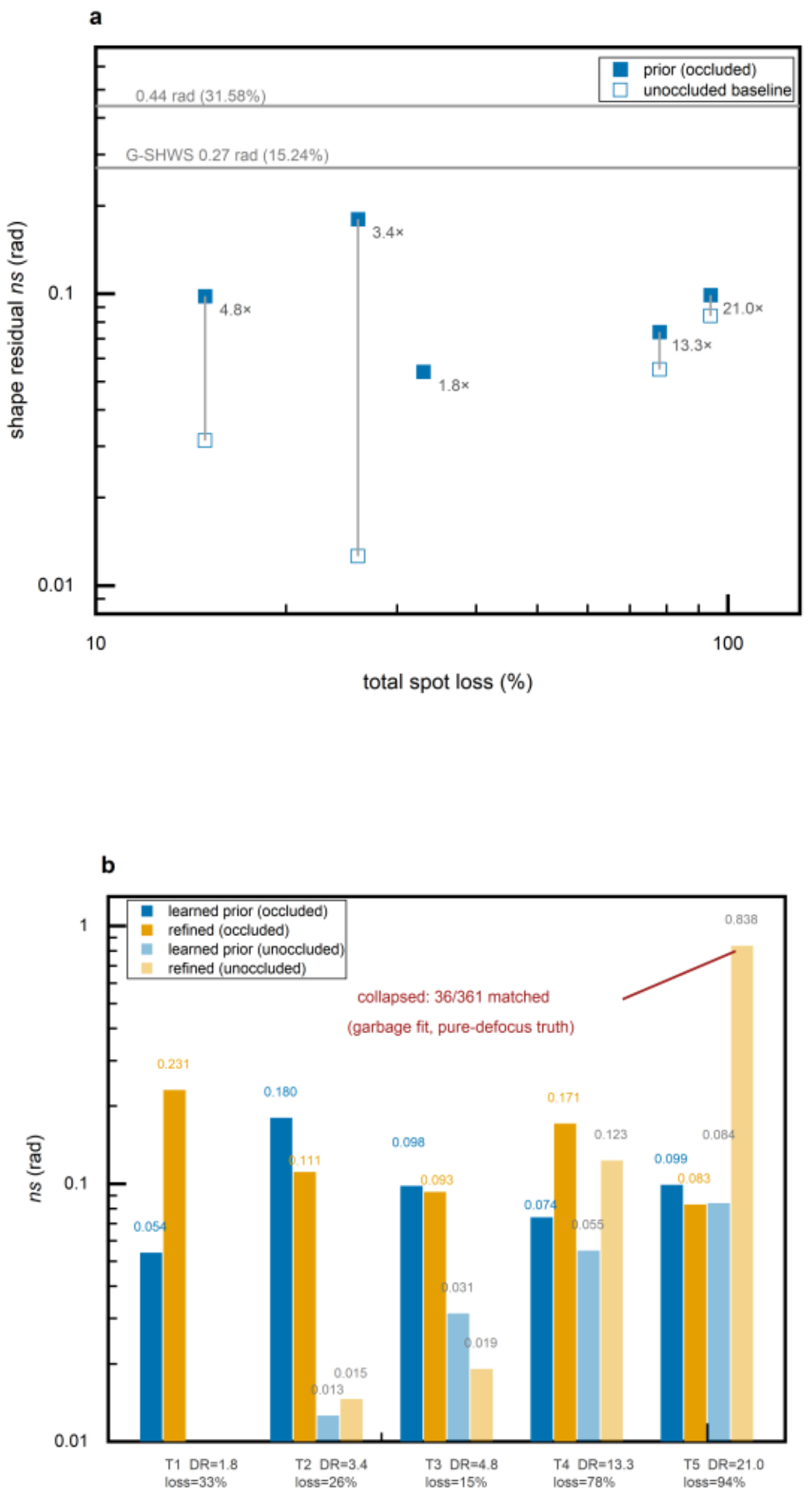

**Fig. 11.** Controlled real occlusion. (a) Shape residual versus total spot loss (natural defocus-driven death plus wire occlusion) across five tiers, DR 1.8–21; paired unoccluded baselines are connected to their occluded counterparts, and the graph-matching literature's continuous-occlusion values (0.27 rad at 15.24%, 0.44 rad at 31.58%, DR 14–20×) are shaded. (b) Prior versus refined gauge, occluded and paired unoccluded: at the deepest tier the refined stage collapses on the unoccluded frame (0.84 rad, 36/361 matched — a garbage fit against the pure-defocus truth) while the learned prior holds at 0.08–0.10 rad — under extreme loss the learned prior carries the reconstruction through the unobserved region.

The occlusion experiments use a matte-black wire at the sensor plane — a single straight boundary, chosen after a periodic-mesh attempt was rejected for its diffraction-induced centroid bias (Supplementary S5) — at five tiers spanning DR 1.8–21 (Fig. 11, Table 6, Methods §4.8). Three tiers provide clean controlled occlusion of 15–33% of the illuminated field with paired unoccluded acquisitions at identical lens positions; two deeper tiers add wire occlusion on top of natural defocus-driven spot death, reaching 77–94% total loss. Three findings. First, graceful degradation with an isolated occlusion cost: the paired differences at 15% and 26% occlusion are +0.067 and +0.168 rad, and every occluded reconstruction remains within 0.05–0.18 rad — against 0.27 rad reported for 15.24% continuous occlusion and 0.44 rad for 31.58% in the graph-matching literature. The comparison carries two asymmetries, stated explicitly: our pure-occlusion tiers sit at lower dynamic range (1.8–4.8 versus 14–20×), and our high-DR tiers are composite conditions (natural death plus wire) rather than pure occlusion. Second, assignment immunity is exact: across all five tiers, not one blocked home enters the matched set — structural spot-loss immunity is a property of the architecture, not of the loss pattern. Third, the mechanism of robustness under extreme loss: at 94% total loss (22 surviving spots on the occluded frame) the refined stage collapses on the paired unoccluded frame (0.84 rad, 36/361 matched — a garbage fit against the pure-defocus truth) while the learned prior holds at 0.08–0.10 rad — the network's learned defocus physics extrapolates smoothly through the unobserved region. Under extreme spot loss the learned prior is not merely an initializer; it is the information carrier. The occluded wavefronts are pure defocus — the lowest-order aberration and, through its radial spot migration, the most aggressive spot killer; high-order aberrations under extreme loss are untested and left to future work.

## 2.8 Where the information ends: Cramér–Rao certificates

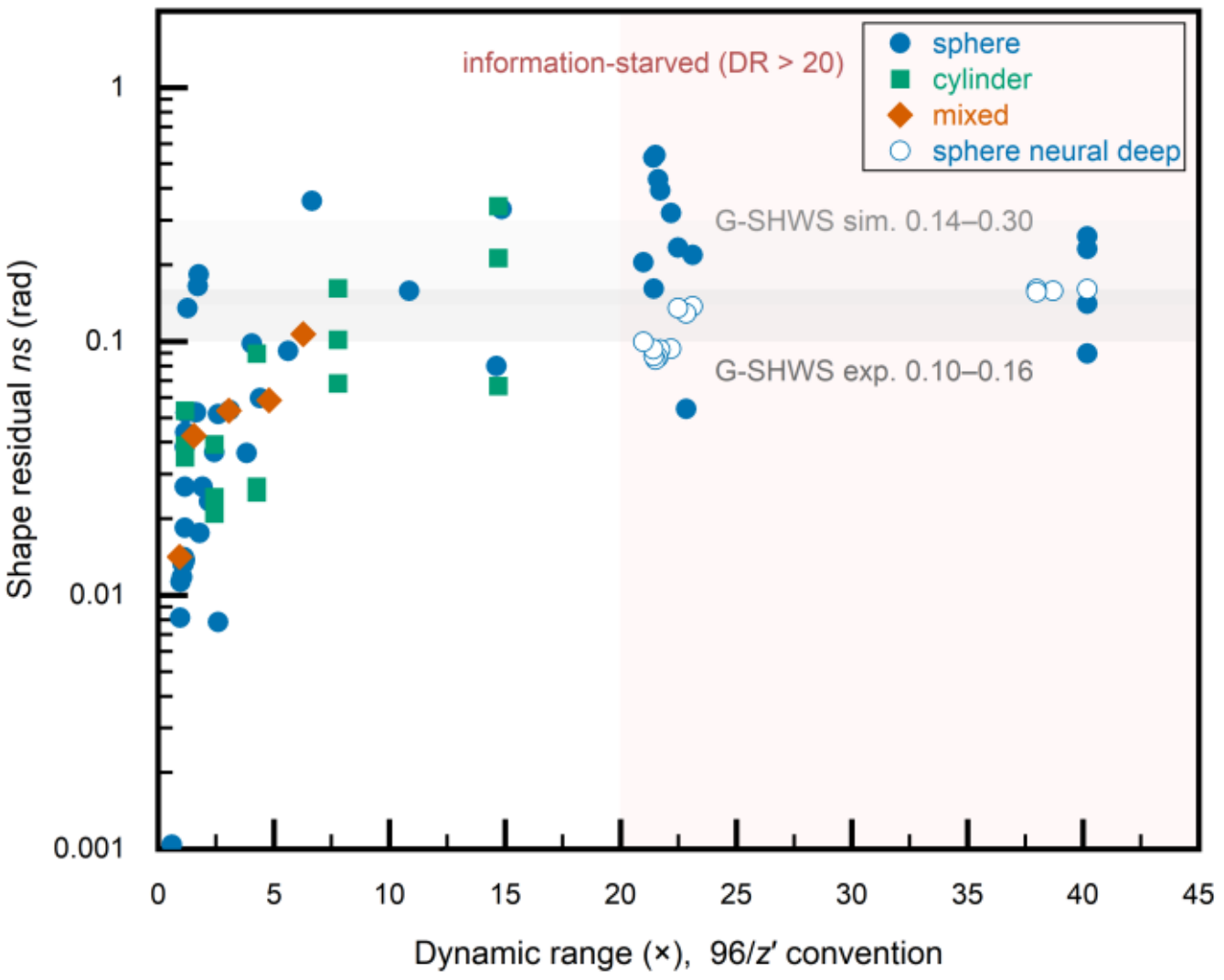

**Fig. 12.** Real-frame accuracy across the three aberration families (defocus, astigmatism at three orientations, mixed), shape residual versus DR, with the G-SHWS reported range shaded for reference; the families form three coherent ns-DR bands.

For each tier, the coefficient error floor set by the centroid noise and the actually matched spot count is computed from the design matrix (Methods §4.6); Fig. 12 collects all three families on one accuracy map. Two findings structure the error budget. First, 39 of the 82 clean metrology-grade tiers (of 97 evaluated; 8 weak-truth and 7 anomaly tiers excluded) sit at or within 1.5× of this bound: on these tiers the pipeline harvests essentially all the information the spot field carries, and further improvement is physically gated — it must come from lowering the noise floor or adding information, not from better algorithms. Second, the DR 2–3 band carries 14–26× of headroom above its bound, and the headroom is localized by diagnosis: the observed displacement field in this band contains 0.2–0.5-pitch outer-ring structure (azimuthal orders $k = 2$ and $k = 4$) that no global 14-mode Zernike field can represent, so the robust fit sacrifices the outer ring (Supplementary S5 records three rejected basis-extension designs and the mechanism of their failure). The noise model itself is dual-component: the random part (temporal centroid jitter) is only 0.001 pitch, so the operative floor is a 0.35-pitch systematic model-mismatch bias — which is why frame averaging buys almost nothing and why the deepest tier (62 matched of 361 homes) reaches 32.9% coefficient error, better than the naive single-model bound of 45.4% because the prior-guided assignment carries legitimate out-of-model information.

## 2.9 Computational efficiency

Timing follows the identical-algorithm rule: every figure below preserves the mathematical pipeline verbatim. Measured per the protocol of §4.7 (RTX A4000 (NVIDIA, Santa Clara, CA, USA), batch 1, warm-state median, $n = 50$ iterations per tier, single acquisition in memory; Table 7), the neural-prior compute chain runs at 57–71ms per acquisition across the low-, mid-, and high-DR tiers: the learned component (network forward) is 4.3ms, while the research-code classical stages dominate — affine preprocessing 27–35ms, spot detection 19–26ms, global assignment 2.5–3.7ms, RANSAC and Cauchy-IRLS together under 2ms. End-to-end, including the ten-frame read-and-average (50–131ms, single-threaded decode), the pipeline runs at 136–202ms per acquisition. The sag-prior pipeline runs at 102–117ms with the reference FFT implementation and 82–98ms with an optimized real-input FFT (rfft2 with conjugate-mirror readout; the pitch readout is verified identical on every tier), its lattice-metrology stage costing 43–45ms reference and 25–27ms optimized, plus 7.9ms for the sag-coefficient fit. The dominant costs are thus classical stages with documented optimization headroom, not the learned component: an OpenCV rewrite of the same detection stage on the full-frame sibling pipeline reduced it from 73ms to 2ms, and the GPU re-implementation of that sibling runs 13.6× faster end-to-end with bit-identical assignment on 52 regression tiers. The engineering projection for the present pipeline on the same hardware class is 20–40ms per frame, with kHz-class closed-loop operation requiring the standard tracking-hybrid mode (full reconstruction at 50–100 Hz refreshing centroid trackers between). No hardware modification is required at any point — unlike fiducial-lenslet anchoring or modified-microlens approaches — which we regard as a deployment-grade property: the system is a software upgrade to a stock sensor.

# 3. Discussion

Three properties make the reported numbers defensible. First, the truth chain: unlike the self-consistency metrics of published real experiments (best-fit quadric residuals in graph-matching SHWS; manual matching inspection in ASM-SHWS), every accuracy number in this paper is referenced to an independent metrology — lattice-frequency $z'$ with four-method cross-validation — extended to a curvature tensor for the cylinder and mixed families, so the numbers carry absolute rather than internal meaning. Second, geometric alignment: the simulation, the training distribution, and the physical experiment share one 19×19 lattice, so the residual simulation-to-reality gap is a property of the physics and the metrology, not of an uncontrolled distribution shift; the input-domain bias probe of §2.3 makes the gap visible in displacement space, and the physics-labeled fine-tune closes it, with the ablation showing the physics labels — not the network capacity, not the data volume — to be the dominant source of the transfer gain. Third, the Cramér–Rao certificates of §2.8 separate the two kinds of remaining error: nearly half of the tiers are at the information limit, and the band with headroom has a diagnosed mechanism.

Against the large-dynamic-range lineage, the position is complementarity with a quantitative edge. This manuscript extends the line opened by ASM-SHWS in this journal with (i) a twofold larger experimentally demonstrated dynamic range (40× versus 20.2×) plus a mixed-aberration matrix absent from the literature; (ii) a physically interpretable two-stage pipeline — a coarse prior with complementary blind spots feeding one exact least-squares kernel — in contrast to per-frame optimization or end-to-end black-box regression; and (iii) accuracy claims referenced to independent metrology. The two-prior architecture is the design consequence of an honest observation: no single prior covers the whole dynamic range — and the ablation of Fig. 3 and Table 1 measures exactly where each one stops. The neural prior is strongest exactly where the lattice is uninformative about anything but its own Fourier peak — deep defocus — succeeding there because it learned the physics of spot death from the renderer; the sag prior is degraded exactly there (0.054–0.542 rad in the deepest band) and succeeds everywhere the lattice is regular, where it is exact rather than learned. The learned prior ties the exact prior on near-focus defocus and leads below DR 3 on astigmatism; its remaining gap is the deepest curvature gears, where the per-lenslet displacement representation cannot express the intra-lenslet anisotropy of a cylindrical wavefront. The occlusion experiments of §2.7 add a second axis to this division of labor: under extreme spot loss the refined stage loses its extrapolation constraints and collapses, while the learned prior — smooth by construction — carries the reconstruction through the unobserved region. The learned prior's role thus extends from assignment initializer to information carrier under loss. Because both feed one kernel, the system's failure modes are those of the kernel (assignment ambiguity), which the residual self-check and the Cramér–Rao certificate make measurable, rather than those of a black box.

The stated limitations are these. Controlled occlusion has been validated on pure-defocus wavefronts (§2.7): the pure-occlusion tiers sit at lower dynamic range than the literature's occlusion conditions, the high-DR tiers are composite (natural death plus wire) conditions, and high-order aberrations under extreme loss remain untested. The truth reference is pitch metrology at ±(5–8)% single-tier uncertainty (up to ±15% beyond $z' \approx 110$ mm, and ±9% at the deepest position where the metrology itself degrades), which caps coefficient-space RE and motivates the shape-residual primary gauge. The near-focus residuals partly inherit the pure-quadric truth assumption over the 3 mm aperture, mitigated by cross-lens transfer, five-repeat reproducibility at the deepest position, and Cramér–Rao consistency, while an interferometric certification of the residual non-spherical content remains a deferred upgrade. The DR 2–3 band remains open with a localized mechanism. The single worst mixed tier (+103%) is diagnosed but not repaired. Closing the learned prior’s deep-curvature gap is the natural next step: a direct coefficient-regression prior trained on cylinder-dominated renders would replace the per-lenslet displacement representation that cannot express intra-lenslet anisotropy — the same representation change that, in our simulation studies, improved deep-band accuracy by one to two orders of magnitude. None of the stated limitations touches the headline claim: on one geometry, with absolute metrology, simulation-grade wavefront reconstruction survives contact with hardware across the full curvature tensor — and where the information ends, the certificate says so.

# 4. Methods

## 4.1 Hybrid principle and notation

Wavefronts are expanded in the 15-mode piston-included Noll-indexed Zernike basis [21] on the 19×19 aperture; piston is removed in all error metrics. The prior's role is restricted to assignment initialization; the reported coefficients always minimize an explicit quadratic objective over detected centroids. For curvature-class wavefronts the prior wavefront is parameterized directly by the two measured principal curvatures, $W(x, y) = x^2/2z'x + y^2/2z'y$, rendered to a per-lenslet displacement field through the same design matrix.

Two-prior ablation protocol: both priors feed the identical assignment and inversion kernel on identical frames and truth; only the prior source is swapped. Neural-prior ablation numbers use the refined gauge; sag-prior numbers use the direct geometric fit gauge — a least-squares fit of the measured tensor field without any network. The neural column uses the multi-session fine-tune, verified equivalent to the single-session checkpoint within repeatability (§2.3); no claim distinguishes the two.

## 4.2 Simulation training

Renderer parameters: 19×19 lattice, 633 nm, $L_{eff} = 4.40$ mm effective (anchored to the sensor factory calibration constants), 150 µm pitch, 5.86 µm pixel, canonical 400×400 net input peak-normalized at generation. Distribution: $z' = 5–170$ mm (45% log-uniform slope 8–54 mrad, 25% 54–270 mrad), 30% mixed-aberration branch (peak-to-valley, PV, 800–21 000 rad), frame-level tilt 10–120 rad RMS, photometric ranges gain 0.9–1.1, background 1–3%, readout noise 0.3–1%. Loss: smooth-L1 on displacement with a 0.55-pitch supervision cap; masked two-channel input; AdamW, single-cycle training with an uncertainty-head stage frozen in backbone. Validation: 15% held-out split, seed 42.

### 4.3 Real-frame fine-tuning

Labels: per-tier analytic displacement field from the adjudicated $z'$ (spherical term) plus tier tilt from reference registration; fragmented/spotless cells masked out of supervision. Data: session-averaged frames of the $f = 60$ mm lens (18 train / 5 holdout, seed 7 frozen); 30% rendered samples mixed against forgetting. Optimization: backbone at reduced learning rate, head at full rate, 5–10 epochs. Validation: intra-batch holdout; cross-lens ($f = 120$ mm lens); fully held-out historical sessions; simulation-side regression check on 24 fixed samples. Input presentation at evaluation is peak-normalized to the training scale; raw-count presentation is a protocol error, not a model input.

### 4.4 Lattice-frequency curvature and tensor metrology

Formal caliber: per-tier FFT pitch metrology, $z' = L_{eff} \cdot p_0/(p - p_0)$ with $L_{eff} = 4.368$ mm; single-tier uncertainty ±(5–8)% (dominated by FFT envelope ripple), up to ±15% beyond $z' \approx 110$ mm. Every tier is cross-validated against ≥1 independent estimate (lattice-fit spot positions, disk-size vergence, rail paraxial bound); >15% disagreement is conflict-grade and excluded from quantitative claims. Rail readings are recorded but never used as truth. Vendor-software radius-of-curvature readouts are recorded per tier as a fourth metrological arm. For cylindrical and mixed wavefronts the measurement is extended to a curvature tensor: two FFT pitch readings along the principal lattice axes yield the tangential and sagittal curvatures separately, giving the mixed family two independent measured truth radii per capture; the sag prior renders the tensor field directly from these two numbers. The lattice-frequency sag prior is computed as two FFTs of the detected spot pattern (one per principal axis), which is what keeps the sag-prior pipeline exact where the lattice is regular and degraded where it is not (deep defocus: pitch dead zone, massive spot death).

### 4.5 Acquisition protocol

All real frames are ten-frame averages unless stated, acquired under the fixed-pose protocol of the project (polarization locked after liquid-crystal (LC) alignment, camera at native resolution, per-tier exposure with peak held below the clipping knee, reference lattice re-acquired per session). Defocus family: spherical test lenses at rail positions spanning $z' = 2.39–170$ mm across four sessions (two lens focal lengths, $f = 60$ mm and $f = 120$ mm, the latter never fine-tuned). Astigmatism family: a cylindrical test lens at five positions × three axis orientations (0°, 30°, 60°). Mixed family: a two-lens path (spherical plus cylindrical lens) at five gears, with a matched single-lens pass as the sphere reference. Truth adjudication per tier follows §4.4; conflict-grade tiers are excluded from all quantitative claims and listed in the supplement.

### 4.6 Error gauges and Cramér–Rao bound

Shape residual (ns): root-mean-square (RMS) of the reconstruction–truth difference after removing the best-fit $[x, y, 1]$ plane and then the best-fit sphere, in rad at 633 nm. Full-field RMS: the same before the best-fit-sphere removal. Coefficient relative error (RE): RMS of the coefficient-vector difference over the 14 non-piston modes, normalized by the truth norm; reported with the ±(5–8)% truth ceiling stated. The per-tier Cramér–Rao bound [29] is $\sigma^2(D^T W D)^{-1}$ with $\sigma = 0.35$ pitch systematic-equivalent (0.001 pitch random component measured negligible), $D$ the 361-home design matrix, $W$ the matched-sparse weighting; deep-tier reporting follows the dual-row convention when prior-guided assignment carries out-of-model information.

### 4.7 Timing protocol

Median of warm-up runs per tier, single acquisition in memory (ten-frame average included where stated), RTX A4000, batch 1. The identical-algorithm rule applies: every acceleration cited preserves the mathematical pipeline verbatim, with assignment-set bit-identity verified against the CPU reference on 52 regression tiers for the GPU implementation of the sibling full-frame pipeline.

### 4.8 Occlusion acquisition and metering

A matte-black wire is placed at the sensor plane (1–2 mm gap, along a lattice row, tensioned) and translated to set the occlusion ratio; each occluded acquisition is paired with an unoccluded acquisition at the identical lens position (pitch-verified within 0.4%), and the no-lens reference is acquired once per session. Occlusion is metered on the occluded frame itself: the 19×19 lattice is fitted, and each home is classified blocked (no detection within 0.45 pitch), partial (energy 10–70% of the local clear median), or clear; homes unilluminated in the paired unoccluded frame are excluded from the occlusion count. Truth $z'$ is per-frame FFT pitch metrology; the lens drifted ~4% across the deepest tier's acquisitions, and each frame is gauged against its own $z'$.

**Acknowledgements.** This work was supported by the National Natural Science Foundation of China (12274156); the National Key Research and Development Program of China (2023YFC2414700); the Fundamental Research Funds for the Central Universities (2024JYCXJJ040); and the Major Technological Innovation Program of HUST (2025ZDKJCX11).

**Author contributions.** Li Wang: methodology, software, experiments, data analysis, writing (original draft). Jiancheng Wei, Wenxue Chu, Zaixing Wen and Han Luo: experimental support. Donglin Ma: conceptualization, supervision, funding acquisition, writing (review & editing).

**Data availability.** All data supporting the results — the complete per-tier acquisition matrix (136 rows), the two-prior ablation records (93 rows), the per-tier Cramér–Rao certificates, the timing archive, and the figure source data — are provided in the Supporting Data package. Trained model checkpoints, evaluation code, and the raw acquisition frames are available from the corresponding author upon reasonable request.

**Conflict of interests.** The authors declare no competing financial interests.

## Figure legends

**Fig. 1.** The two-stage architecture: a replaceable coarse prior — a neural displacement field, or an exact sag prior from lattice-frequency metrology — fixes the spot assignment; one physical least-squares kernel delivers the reported coefficients. The two priors have complementary blind spots: the neural prior covers general and defocus-dominated wavefronts and is the only prior that remains accurate in deep defocus; the sag prior covers curvature-class wavefronts and is exact where it applies (degrading where spot death starves the lattice).

**Fig. 2.** Uncertainty calibration on real frames (12 274 lenslet evaluations, 34 tiers): predicted uncertainty versus realized displacement error, binned. Ranking is monotone; the two-to-threefold conservative absolute scale is the safe direction for gating.

**Fig. 3.** The division of labor, measured. Both priors are run on identical frames, truth, and kernel across the 92 acquisitions of the three families (shape residual ns; log scale): the neural prior (blue) and the lattice-frequency sag prior (orange) tie in the near-focus defocus band, hand off near DR $\approx 3$ on astigmatism, and separate progressively at the deepest mixed gears. Per-band medians in Table 1; per-tier records in Supplementary S4.

**Fig. 4.** Simulated shape-residual distribution by DR band on held-out rendered frames ($n = 90$, of which 61 DR-tagged; box: median and quartiles), with the raw-prior and refined gauges shown side by side. The near-focus band ($n = 42$) medians at 0.023 rad.

**Fig. 5.** The input-domain bias probe. On a near-zero-aberration real frame (reference lattice as background), the simulation-trained network reads a coherent spurious displacement field (left, median magnitude 20 px); after input-scale correction and physics-labeled fine-tuning the residual is confined to the gauge-null subspace (right, median 3.3 px).

**Fig. 6.** The real-frame dynamic-range sweep for the defocus family: per-acquisition shape residual versus DR (log scale); the 0.10–0.16 rad band reported for graph-matching large-dynamic-range SHWS is shaded for difficulty alignment.

**Fig. 7.** What the sensor sees, and what the pipeline recovers, in the defocus family at the near-plane reference and at low (DR = 0.9×), mid (4.4×), high (21.7×), and deepest (40.2×, $z' = 2.39$ mm) dynamic range: acquired frame of the 19×19 field; reconstructed wavefront in top view and 3D perspective; viridis color scale, wavefront height in µm (per-row); the shape residual ns is inset per tier.

**Fig. 8.** The astigmatism family. (a) Amplitude recovery versus cylinder position, at cylinder-axis orientations of 0°, 30°, and 60°: the median amplitude deviation is ≈3% with orientation invariance; a single high-DR tier reads −41%. (b) Recovered-versus-true astigmatism amplitude. (c) Phase maps (frame | reconstruction | truth | residual) at low-, mid-, and high-DR tiers.

**Fig. 9.** The mixed-aberration experiment. (a) The two-lens optical path. (b) The lattice-frequency tensor of every capture: two parallel point clouds, one per principal curvature, cleanly separated across all defocus gears. (c) The apparent tangential–sagittal focus separation Δ versus defocus gear: constant at 10.0 ± 1.0 mm across DR 2–30× — the decomposition law.

**Fig. 10.** Mixed-tier reconstruction. (a) The sphere-component check: recovered tangential radius versus the single-lens reference at the same position (unperturbed within metrology uncertainty). (b) Astigmatism amplitude recovery at the five mixed tiers (−11% to +16% at the signal-dominant tiers; the large relative deviations at tiers A/B reflect their near-zero truth amplitudes, $|a0| < 0.03$ mm). (c) Phase maps (frame | reconstruction | truth | residual) at all five mixed tiers (A–E).

**Fig. 11.** Controlled real occlusion. (a) Shape residual versus total spot loss (natural defocus-driven death plus wire occlusion) across five tiers, DR 1.8–21; paired unoccluded baselines are connected to their occluded counterparts, and the graph-matching literature's continuous-occlusion values (0.27 rad at 15.24%, 0.44 rad at 31.58%, DR 14–20×) are shaded. (b) Prior versus refined gauge, occluded and paired unoccluded: at the deepest tier the refined stage collapses on the unoccluded frame (0.84 rad, 36/361 matched — a garbage fit against the pure-defocus truth) while the learned prior holds at 0.08–0.10 rad — under extreme loss the learned prior carries the reconstruction through the unobserved region.

**Fig. 12.** Real-frame accuracy across the three aberration families (defocus, astigmatism at three orientations, mixed), shape residual versus DR, with the G-SHWS reported range shaded for reference; the families form three coherent ns-DR bands.

# Tables

**Table 1: Two-prior ablation on identical frames and truth (same assignment and inversion kernel; shape residual ns in rad). Neural column: refined gauge; sag column: direct geometric gauge.**

| Family | Band (DR) | n | Neural prior | Sag prior | Leader |
| --- | --- | --- | --- | --- | --- |
| Defocus | < 3 | 48 | 0.0096 | 0.0097 | tie |
| Defocus | 3–10 | 7 | 0.0994 | 0.0916 | sag |
| Defocus | 10–20 | 4 | 0.1866 | 0.1582 | sag |
| Defocus deepest | > 20 | 14 | 0.2741 | 0.2330 | sag 1 |
| Astigmatism | < 3 | 3 | 0.0257 | 0.0389 | neural |
| Astigmatism | 3–10 | 10 | 0.1308 | 0.0530 | sag |
| Mixed, two-mirror | all gears | 5 | 0.0724 | 0.0533 | sag (4/5 tiers; neural |

| | | | | |
| --- | --- | --- | --- | --- |
| | | | | wins gear B) |

1 On the raw-prior gauge the deepest-band ordering reverses (median 0.114 versus 0.233 rad, §2.4): the refined gauge adds variance for both priors where survival collapses. Defocus rows include all tiers (clean-tier bands in Table 4); astigmatism DR on the $192/z'$ full-aperture convention.

**Table 2: Simulation benchmark. Prior = raw network output; refined = full physical stage. ns in rad, n = samples.**

| Gauge | DR < 3 | DR 3–8 | DR 8–20 | Global |
| --- | --- | --- | --- | --- |
| prior ns (n) | 0.0043 (52) | 0.0051 (5) | 0.0058 (4) | 0.0061 (90) |
| refined ns (n) | 0.0232 (42) | 0.0439 (3) | 0.0340 (3) | 0.0340 (63) |

**Table 3: Ablation of the fine-tuning protocol (all variants initialized from the same simulation-trained checkpoint; shape residual ns in rad, prior gauge).**

| Variant | Cross-lens set (f = 120 mm) | Held-out session (35 tiers) | Simulation field error (px) | Attribution |
| --- | --- | --- | --- | --- |
| Full protocol | 0.0065 | 0.0093 | 11.8 | reference |
| A: labels without registered tilt | 0.0069 | 0.0097 | 11.7 | neutral (≤5%), retained |
| B: no rendered mixture | 0.0055 | 0.0079 | 25.0 | forgetting insurance (2.1×), necessary |
| C: detection-derived (self-trained) labels | 0.0192 | 0.0247 | 11.3 | physics labels dominate (2.7–3×), the main source |

**Table 4: Real-frame shape residuals by aberration family. Defocus: neural prior; astigmatism and mixed: sag prior. DR on the 19×19 field-edge convention ($96/z'$); astigmatism DR additionally quoted on the full-aperture convention ($192/z'$) as used in the quadric literature.**

| Family | Prior | DR range | Tiers | ns median (rad) | ns range (rad) |
| --- | --- | --- | --- | --- | --- |
| Defocus (near-focus) | neural | 0.56–1.72 | 41 | 0.0019 | 0.0002–0.0128 |
| Defocus (mid) | neural | 1.76–6.78 | 14 | 0.0205 | 0.0082–0.0726 |
| Defocus (deep + deepest) | neural | 10.9–40.2 | 18 acq. | 0.124 | 0.055–0.225 |
| Defocus, all acquisitions | neural | 0.56–40.2 | 111 | 0.0087 | 0.0002–0.2254 |
| 20×-class anchors | neural | 8.20–11.50 | 3 | 0.039 | 0.026–0.096 |
| Astigmatism (3 orientations) | sag | 1.4–29.4 ($192/z'$ astig. convention) | 15 | 0.035 (DR<10) / 0.053 (all) | 0.021–0.34 |
| Mixed (two-mirror) | sag | defocus 0.9–6.3× ($96/z'x$) + astig. to 36× ($192/z'y$) | 5 | 0.0533 | 0.0142–0.1068 |
| Literature (graph-matching, 14–20×) | — | 14–20× | — | 0.10–0.16 | — |

**Table 5: Curvature-tensor metrology of the mixed family. Δ = apparent tangential–sagittal focus separation; amplitude recovery at signal-dominant tiers.**

| Quantity | Value |
| --- | --- |
| Apparent focus separation Δ across defocus gears | 10.0 ± 1.0 mm (constant, DR 2–30×) |
| Principal-curvature sweep ($z'x$ / $z'y$) | 102.2 → 15.3 mm / 92.3 → 5.4 mm |
| Astigmatism amplitude recovery (signal-dominant tiers) | −11% to +16% (worst tier −41%, high-DR single) |
| Astigmatism amplitude recovery (orientation triplet, 0.362 mm) | −3.3% / −2.4% / +2.3% |
| Tiers within 1.5× of the Cramér–Rao bound | 39 / 82 (48%) |

**Table 6: Controlled real occlusion (matte-black wire at the sensor plane; prior = learned-prior RANSAC gauge, refined = refined gauge; unc = paired unoccluded baseline). Total loss = natural defocus-driven death + wire occlusion, of the 361-home field.**

| Tier | $z'$ (mm) | DR | Wire occlusion (of lit) | Total loss | ns prior (unc) | ns refined |
| --- | --- | --- | --- | --- | --- | --- |
| 1 | 52.5 | 1.8 | 33.0% | 33% | 0.054 (—) | 0.231 |
| 2 | 28.5 | 3.4 | 26.0% | 26% | 0.180 (0.013) | 0.111 |
| 3 | 20.0 | 4.8 | 14.9% | 15% | 0.098 (0.031) | 0.093 |
| 4 | 7.22 | 13.3 | 3.3% / 17.4% | 77–79% | 0.093 / 0.074 (0.055) | 0.263 / 0.171 |
| 5 | 4.5 | 21 | 41% / 46% | 94% | 0.129 / 0.099 (0.084) | 0.271 / 0.083 |

**Table 7: Per-stage latency (median ms, warm state, n = 50 per tier, batch 1, single acquisition in memory, RTX A4000). Ranges span the low-, mid-, and high-DR timing tiers of each pipeline.**

| Stage | Neural-prior pipeline | Sag-prior pipeline |
| --- | --- | --- |
| Affine preprocessing | 27–35 | 26–34 |
| Spot detection | 19–26 | 19–25 |
| Prior stage | 4.3 (network forward) | 43–45 (FFT, reference) / 25–27 (FFT, optimized) + 7.9 (sag fit) |
| RANSAC coarse inversion | 1.2 | — |
| Global assignment (wrap-resolved) | 2.5–3.7 | 3.1–4.1 |
| Cauchy-IRLS inversion | 0.4–0.6 | 0.4–0.5 |
| Compute-chain total | 57–71 | 102–117 (reference) / 82–98 (optimized) |
| Ten-frame read-and-average (I/O) | 50–131 | 50–67 |
| End-to-end | 136–202 | 132–184 |

## Supplementary Information

S1. Full-frame legacy results. Before the 19×19 protocol of this paper, the hybrid principle was validated on the full 40×40 aperture of the same sensor class (full-aperture $192/z'$ convention — twice the main-text DR). Archived results include: a 35-tier fixed-pose defocus response curve establishing the near-flat repair by dual-checkpoint routing; a 44-tier migration sweep stating the learned prior's operating envelope, including the DR 2–3.5 open band later diagnosed on the 19×19 protocol; and the flagship anchors of that protocol (23.0× at 1.93% coefficient error, 20.9× cylindrical at 3.73%). These results are superseded for claim-making by the 19×19 protocol and are archived for capability context; their gauges, checkpoints, and DR conventions differ and are not mixed with the main-text numbers.

S2. Legacy 19×19 simulation geometry. The earliest simulation line (19×19, 532 nm, 5.0 mm effective focal length) produced coefficient-level results that remain useful as in-distribution render benchmarks (e.g., 0.006% median coefficient error at 50% discrete spot loss at low dynamic range; 0.061–0.291% at 21× through 31.6% discrete loss). The geometry differs from the physical sensor of this paper (633 nm, 4.368 mm) and these numbers are cited as prior-work context only; the simulation benchmark of the main text (Fig. 4) is the authoritative one.

S3. Per-tier three-line tables. Complete per-acquisition metrics ($z'$, DR, matched counts, prior and refined gauges for RE and ns, metrology grade) for the complete acquisition matrix — 111 defocus acquisitions across four sessions, 15 astigmatism tiers at three axis orientations, and the mixed-family captures with their single-lens references — exported as supplementary Table S3 (Supporting_Data.xlsx, sheet S3_acquisition_matrix, 136 rows); the band medians of Table 4 of the main text are computed from this table.

S4. Mixed and astigmatism per-tier diagnostics. Per-tier records of the mixed family (principal-curvature readings, matched counts, amplitude recovery, the C-tier outlier diagnosis) and of the astigmatism matrix (orientation-resolved amplitude recovery), with the lattice-frequency tensor readings alongside each reconstruction; the two-prior ablation of Table 1 is exported per tier with both gauges (neural refined, sag direct) as supplementary Table S4 (Supporting_Data.xlsx, sheet S4_two_prior_ablation, 93 rows).

S5. Failure archive. Four repair attempts were made and rejected, each with mechanism. (i) Proxy-spot filling of dead subapertures from RANSAC coefficients: at 0% missing it worsens the estimate (0.218 → 4.270 rad) because synthetic filling is information-free under a linear forward model while injecting prior bias; at 52.9% continuous loss it changes nothing. (ii) Design-matrix extension to close the DR 2–3 band: per-ring radial corrections absorbed the outer-ring structure (a near-focus session near-focus nosphere 1.35 → 0.83 rad) but the truncated 15-mode report was distorted (target band 3.5 → 5.8 rad), and ridge-penalized variants over three decades of penalty did not escape the trade-off; a 21-mode global extension degraded the target band seventeenfold. (iii) Auxiliary structure head: a 12-dimension per-ring azimuthal-amplitude head trained with matched render supervision held out at noise-level correlation (0.009–0.065) with the injected structure, and contaminated the primary output (up to 240 pp) — rejected on both grounds. (iv) Controlled real-occlusion acquisition with a mesh at the sensor plane: at 7.8% grid occlusion the reconstruction degraded 6.4× against a matched unoccluded pair, the excess traced to mesh-diffraction centroid bias; the experiment is deferred as a confounded test. A follow-up with a matte-black wire at the sensor plane (single straight boundary, no periodic structure) succeeded and is reported in §2.7. This archive also records the 13.6× GPU re-implementation of the full-frame sibling pipeline (bit-identical assignment on 52 regression tiers) and the physical-iris operating note.

S6. Normalization constants and training configurations. All normalization recipes (image peak normalization at generation, per-mode coefficient bounds, z-score layers where present, supervision-cap and loss parameters, mix ratios, and learning-rate schedules) are tabulated from the training scripts and verified against stored checkpoints, so that every pipeline described in the main text can be reproduced from the supplement alone.